\documentclass[10pt,journal,onecolumn]{IEEEtran}

\usepackage{amsmath,amssymb,amsfonts,amsthm}
\usepackage{graphicx,multirow,booktabs}
\usepackage{stfloats}
\usepackage{placeins}
\usepackage{capt-of}
\usepackage{array,ragged2e}
\usepackage{algorithm}
\usepackage{algpseudocode}
\usepackage{tikz}
\usepackage{microtype}
\usepackage[nocompress]{cite}
\usepackage{url}
\usepackage[hidelinks]{hyperref}
\usetikzlibrary{arrows.meta,positioning}
\tikzset{
  schedule/.style={font=\footnotesize, line cap=round, line width=.52pt},
  multiplier/.style={inner sep=.55pt},
  operands/.style={inner sep=1.1pt},
  dependency/.style={
    -{Straight Barb[length=2.5pt,width=2.5pt,line width=.48pt]},
    shorten >=.8pt, shorten <=.55pt
  },
  lane wire/.style={dependency, line width=.33pt},
  reuse/.style={dependency, draw=black!85, line width=.47pt},
  stagebox/.style={draw=black!85, dashed, rounded corners=1.7pt, line width=.56pt}
}
\newcommand{\simdinput}[2]{$#1,\,#2$}
\newcommand{\simdinputheight}{.34}
\newcommand{\simdstackoperands}{%
  \renewcommand{\simdinput}[2]{\shortstack[c]{$##1$\\[.5pt]$##2$}}%
  \renewcommand{\simdinputheight}{.58}%
}
\newcommand{\simdproduct}[6]{%
  \node[operands] (#1-in) at (#2,{#3+\simdinputheight}) {\simdinput{#4}{#5}};
  \node[operands] (#1-out) at (#2,{#3-.34}) {$#6$};
  \draw[lane wire] (#1-in.south) -- (#1-out.north);
  \node[multiplier] at (#2,#3) {$\times$};
}
\newcommand{\simdgroup}[4]{%
  \draw[stagebox] (#1,{#2-.128}) rectangle (#3,{#2+.128});
  \node[fill=white,inner sep=.5pt,anchor=east] at ({#3-.035},#2) {$M_{#4}$};
}
\newcommand{\simdreuse}[2]{%
  \draw[reuse] (#1-out.south) -- (#2-in.north);
}
\newcolumntype{L}[1]{>{\RaggedRight\arraybackslash}p{#1}}

\theoremstyle{plain}

\theoremstyle{definition}

\newtheorem{remark}{Remark}

\newcommand{\alginputline}[2]{%
  \Statex\parbox[t]{\linewidth}{\raggedright\hangindent=4.8em\hangafter=1
  \textbf{#1:}~#2\par}%
}
\newcommand{\algorithmlink}[1]{\hyperref[#1]{Algorithm~\ref*{#1}}}
\newcommand{\algorithminvoke}[2]{\hyperref[#1]{\mathsf{#2}}}

\begin{document}
\raggedbottom

\title{AVXMIKE: Accelerating MIKE\\with AVX-512 on x86 Processors}
\author{Yunqi Wen, Zhi Hu, and Xuzhe Liu%
  \IEEEcompsocitemizethanks{%
    \IEEEcompsocthanksitem Y. Wen, Z. Hu, and X. Liu are with the School of Mathematics
    and Statistics, Central South University, Changsha, China. Email:
    huzhi\_math@csu.edu.cn.}%
  \thanks{\protect\rule{0pt}{1.7\baselineskip}(Corresponding author: Zhi Hu.)}}

\IEEEtitleabstractindextext{%
\begin{abstract}
Module Isogeny Key Exchange (MIKE) is an emerging post-quantum non-interactive key
exchange proposal based on a Hermitian module action on supersingular elliptic curves. It combines compact public keys and efficient key
agreement with a concise reference implementation, making it a promising
candidate for practical use. AVX-512 has accelerated related cryptographic
software on x86 by exploiting parallelism in multiprecision arithmetic.
To exploit this parallelism in MIKE, we present AVXMIKE, a low-latency
implementation designed for constant-time execution. It covers all six
FastMIKE and RigorousMIKE parameter sets. We tailor field arithmetic to
x86 processors using AVX-512 integer fused multiply-add instructions
and apply a Montgomery bias to remove a conditional subtraction in
extension-field multiplication. We simplify
projective inversion in theta coordinates and reorganize multiplications
in elliptic-curve and theta arithmetic to expose independent operations. Moreover, 
we use measured SIMD costs to select strategies for the elliptic-curve
and four-dimensional theta isogeny chains by dynamic programming.
Compared with the original C implementation using optimized 64-bit field
assembly on the same processor, AVXMIKE accelerates complete Keygen and
Exchange by $2.17$--$2.93\times$ and $2.38$--$3.20\times$ on the Intel Core
i7-11800H, and by $2.14$--$2.84\times$ and $2.92$--$3.97\times$ on the AMD
Ryzen~7~9700X, respectively.
\end{abstract}
}

\maketitle
\IEEEdisplaynontitleabstractindextext

\section{Introduction}
\label{sec:introduction}

A sufficiently powerful quantum computer could break widely deployed
public-key schemes based on integer factorization and discrete logarithms.
The transition to post-quantum cryptography changes the arithmetic
performed on general-purpose processors~\cite{nist2026transition}.
Depending on the scheme, software may need to handle wider integers
or polynomials with more coefficients. On x86, single-instruction
multiple-data (SIMD) extensions have widened from 128 bits with SSE2
to 256 bits with AVX2 and 512 bits with AVX-512. The integer fused
multiply-add (IFMA) instructions in AVX-512 operate on eight pairs of
52-bit integers at a time, making it possible to process independent
limb products in parallel~\cite{intel_sdm}.

Isogeny-based cryptography draws on maps between elliptic curves or
between higher-dimensional abelian varieties~\cite[Sec.~1]{basso2026prism}
and can achieve compact representations for public keys and signatures.
CSIDH, for example, encodes a public key as a single elliptic-curve
coefficient, and SQIsign uses compact public keys and
signatures~\cite{castryck2018csidh,defeo2020sqisign}. MIKE (Module Isogeny
Key Exchange) is an emerging proposal for non-interactive key exchange based on a Hermitian module action. Each party computes a shared secret using
its own secret key and the other party's public key. MIKE combines
efficient key agreement with a concise reference implementation and
compact public keys (80 bytes for Level-I FastMIKE)~\cite{mike2026}.

The six FastMIKE and RigorousMIKE parameter sets use primes of 318 to
764 bits. In our measurements of the reference implementation
(Section~\ref{sec:performance}), key generation (Keygen) spends most
of its time evaluating an elliptic-curve isogeny chain over a quadratic
extension field. Shared secret computation (Exchange) is dominated by a
four-dimensional isogeny chain evaluated in theta coordinates over the
prime field. Both chains repeatedly perform field multiplications and
squarings. The implementation challenge is to find independent operations
within each call and arrange them for parallel execution with AVX-512IFMA.

Previous work has used AVX-512 to accelerate the CSIDH group action
and to vectorize field and curve arithmetic in
SIKE~\cite{cheng2021csidh,TCHES:CFGR22}. Vectorized implementations of SQIsign
also exploit parallelism in field arithmetic and two-dimensional theta
isogenies~\cite{defeo2026arm,wang2026simd,aardal2026vectorized}. Our earlier
work on SQIsign~3.0 verification uses measured SIMD costs to select
isogeny-chain strategies~\cite{wen2026avx512}.

We present AVXMIKE, an AVX-512 implementation designed for constant-time
execution. It covers complete Keygen and Exchange for all six FastMIKE
and RigorousMIKE parameter sets. Our contributions are as follows.
\begin{itemize}
    \item We develop prime- and extension-field arithmetic for x86
    processors, adapting product accumulation and carry extraction to
    the target microarchitecture. Operand bounds allow us to defer
    conditional reductions, and a Montgomery bias removes a conditional
    subtraction in extension-field multiplication.
    \item We use relations among theta null coordinates to reduce the
    cost of projective inversion during coefficient preparation. We
    also reorder multiplications in elliptic-curve and theta arithmetic
    to shorten dependency chains and expose independent products for SIMD.
    \item We select strategies for the elliptic-curve and four-dimensional
    theta isogeny chains by dynamic programming using measured SIMD costs.
    The cost models account for batched evaluation of saved points and
    for reuse of doubling coefficients in the four-dimensional chain.
\end{itemize}

Across the tested Intel and AMD processors, AVXMIKE achieves speedups
of up to $2.93\times$ for complete Keygen and $3.97\times$ for complete
Exchange relative to the original C implementation with optimized
64-bit field assembly on the same processor.

\noindent\textbf{Organization.}
Section~\ref{sec:preliminaries} introduces MIKE and the relevant SIMD
instructions. Section~\ref{sec:finite-field} presents the finite-field
arithmetic, and Sections~\ref{sec:ec-chains} and~\ref{sec:theta-chains}
describe the elliptic-curve and four-dimensional theta isogeny chains.
Section~\ref{sec:performance} reports the performance results.

\section{Preliminaries}
\label{sec:preliminaries}

We recall MIKE's module action and theta coordinates, summarize its
key exchange protocol, and introduce the AVX-512 instructions and SIMD notation.

\subsection{Mathematical Background of MIKE}
\label{sec:representations}

MIKE uses primes $p=c2^f-1$, where $c$ is positive and odd and $f\geq3$.
Write $\mathbb F_p$, $\mathbb F_{p^2}$ and $\overline{\mathbb F}_p$ for the
prime field, its quadratic extension and an algebraic closure.
The $p$-power Frobenius $\sigma$ conjugates field elements, curve
coefficients and point coordinates. For a commutative algebraic group $A$,
write $0_A$ for its identity, $[m]$ for multiplication by an integer $m$,
and $A[m]=\ker[m]$. An isogeny is a surjective group morphism with finite kernel.

The module action extends isogeny computations from curves to products.
Let $K=\mathbb Q(\sqrt{-p})$ and $R=\mathbb Z[(1+\sqrt{-p})/2]$, with
conjugation inherited from $K$. An abelian variety is a connected
projective algebraic group. An $R$-orientation on such a variety $A$ is an
embedding $\iota:R\hookrightarrow\operatorname{End}(A)$, where
$\operatorname{End}(A)=\operatorname{End}_{\overline{\mathbb F}_p}(A)$.
For a full-rank $R$-lattice $M\subseteq R^n$, that is, a finitely generated
$R$-submodule of finite index, MIKE defines~\cite[Section 2.1]{mike2026}
\begin{equation}
 \begin{gathered}
 A^n[M]=\Bigl\{(P_1,\ldots,P_n):\sum_{k=1}^n\iota(a_k)(P_k)=0_A\\
       \text{for every }(a_1,\ldots,a_n)\in M\Bigr\},\\
 M\cdot_R A=A^n/A^n[M].
 \end{gathered}
 \label{eq:module-action-background}
\end{equation}
The quotient has dimension $n\dim A$ and inherits the diagonal
$R$-orientation. MIKE uses positive definite Hermitian forms on $M$ to
equip the relevant quotients with principal polarizations
\cite[Section 2.4]{mike2026}.

For the base supersingular curve $E'_0:y^2=x^3-x$, write
$\mathcal O_0=\operatorname{End}(E'_0)=R\oplus Ri$, where $\sqrt{-p}$
acts as Frobenius and $i^2=-1$. For a nonzero left $\mathcal O_0$-ideal
$I$, the map $\rho_0(\alpha+\beta i)=(\alpha,\beta)$ gives the rank-two
lattice $M_I=\rho_0(I)$~\cite[Example 2.2]{mike2026}.

For a maximal supersingular curve $E/\mathbb F_{p^2}$, its Weil
restriction $W(E)$ to $\mathbb F_p$ becomes $E\times E^\sigma$ over
$\mathbb F_{p^2}$. Scholten's construction quotients this product by
$\{(P,\sigma(P)):P\in E[2]\}$ to obtain the principally polarized
surface $W'(E)$ with the descent and $R$-orientation specified by MIKE
\cite{santosreijnders2026kummer,mike2026}.

For secret isogenies $\varphi_A:E'_0\to E_A$ and
$\varphi_B:E'_0\to E_B$, let $I_A$ be the endomorphisms of $E'_0$
annihilating $\ker\varphi_A$, and define $I_B$ analogously.
Set $M_A=\rho_0(I_A)$ and $M_B=\rho_0(I_B)$.
MIKE identifies $M_A\cdot_R E'_0$ with $W'(E_A)$, and similarly for Bob,
respecting the induced orientations and polarizations
\cite[Corollary 3.1]{mike2026}. Both parties obtain isomorphic fourfolds
\begin{equation}
 \begin{aligned}
 X_{AB}&\simeq M_A\cdot_R W'(E_B)\\
 &\simeq(M_A\otimes_R M_B)\cdot_R E'_0\\
 &\simeq M_B\cdot_R W'(E_A),
 \end{aligned}
 \label{eq:mike-shared-fourfold}
\end{equation}
where $\otimes_R$ is tensor product over $R$ and the isomorphisms respect
the orientations and polarizations~\cite[Sections 3 and 4.3]{mike2026}.

These principally polarized fourfolds are of Weil type
\cite{vangeemen1996theta}. Each such fourfold $\mathcal A$ admits an embedding
$\mathbb Z[i]\hookrightarrow\operatorname{End}(\mathcal A)$ whose image $[i]$ acts
on the tangent space at $0_{\mathcal A}$ with eigenvalues $i,-i$, each of multiplicity
two~\cite[Definition 4.1]{mike2026}.

A compatible level-two theta structure~\cite{mumford1966equations} on
$\mathcal A$ gives
coordinates $\theta^{\mathcal A}(X)=(\theta_0^{\mathcal A}(X):\cdots:\theta_{15}^{\mathcal A}(X))\in\mathbb P^{15}$
for points modulo sign. Vectors differing by a common nonzero scalar
represent the same point. In arithmetic formulas, the same notation denotes
a chosen nonzero coordinate representative. The theta null point
$\theta^{\mathcal A}(0_{\mathcal A})$ supplies
arithmetic constants. In MIKE's adapted structure, the $[i]$ symmetry
gives six coordinate equalities, allowing us to store the theta null point
using ten coordinates. Arbitrary points still require sixteen
coordinates~\cite[Lemma H.5]{mike2026}.

\begin{table*}[!t]
\centering
\small
\setlength{\tabcolsep}{4pt}
\caption{512-bit instruction measurements from uops.info~\cite{UopsInfo2026}.}
\label{tab:intel-amd-ifma}
\begin{tabular}{@{}llrrlrrl@{}}
\toprule
& & \multicolumn{3}{c}{Intel Tiger Lake} & \multicolumn{3}{c}{AMD Zen 5}\\
\cmidrule(lr){3-5}\cmidrule(lr){6-8}
Instruction & Role & Latency & CPI & Ports & Latency & CPI & Pipes\\
\midrule
\texttt{VPMADD52LUQ}, \texttt{VPMADD52HUQ}
& Accumulate low/high products & 4 & 1.00 & \texttt{p0}
& 3 & 0.50 & \texttt{FP0/1}\\
\texttt{VPSRLQ} (immediate) & Extract carries & 1 & 1.00 & \texttt{p0}
& 1 & 0.50 & \texttt{FP2/3}\\
\texttt{VPMULTISHIFTQB} & Extract carries & 3 & 1.00 & \texttt{p5}
& 2 & 0.50 & \texttt{FP0/1}\\
\texttt{VPANDD} & Mask bits & 1 & 0.50 & \texttt{p0/5}
& 1 & 0.25 & \texttt{FP0/1/2/3}\\
\texttt{VPADDQ} & Add limbs & 1 & 0.50 & \texttt{p0/5}
& 1 & 0.25 & \texttt{FP0/1/2/3}\\
\texttt{VPSUBQ} & Subtract limbs & 1 & 0.50 & \texttt{p0/5}
& 1--2 & 0.25 & \texttt{FP0/1/2/3}\\
\texttt{VPSLLQ} (immediate) & Align carries & 1 & 1.00 & \texttt{p0}
& 1 & 0.50 & \texttt{FP2/3}\\
\texttt{VPXORD} & Bitwise XOR & 1 & 0.50 & \texttt{p0/5}
& 1 & 0.25 & \texttt{FP0/1/2/3}\\
\texttt{VPERMQ} (immediate control) & Permute lanes & 3 & 1.00 & \texttt{p5}
& 4 & 0.50 & \texttt{FP1/2}\\
\texttt{VPERMQ} (vector control) & Permute lanes & 3 & 1.00 & \texttt{p5}
& 4--5 & 0.50 & \texttt{FP1/2}\\
\texttt{VPERMI2Q}, \texttt{VPERMT2Q}
& Permute across two vectors & 3 & 1.00 & \texttt{p5}
& 4 & 0.50 & \texttt{FP1/2}\\
\texttt{VPBLENDMQ} & Select lanes & 1 (1) & 0.50 & \texttt{p0/5}
& 1 (2) & 0.25 & \texttt{FP0/1/2/3}\\
\bottomrule
\end{tabular}
\end{table*}

\subsection{MIKE Protocol}
\label{sec:mike-protocol}

\begin{figure}[!t]
\centering

\includegraphics[width=0.6\columnwidth]{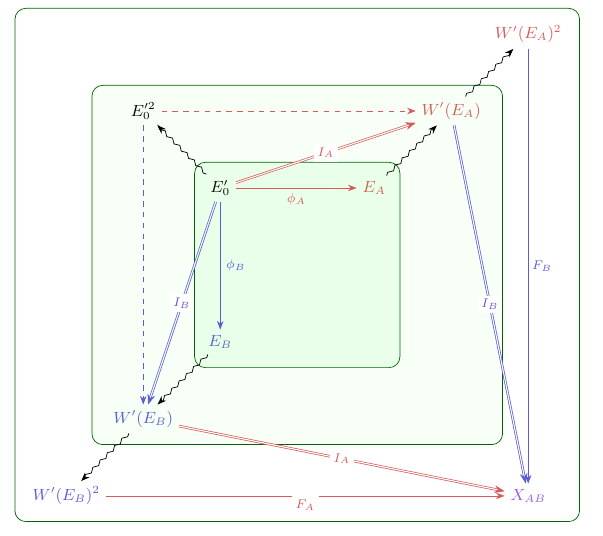}
\caption{MIKE key generation and key agreement. Reproduced from
\cite[Fig.~4]{mike2026} (CC BY 4.0).}
\label{fig:mike-protocol}
\end{figure}

Figure~\ref{fig:mike-protocol} summarizes MIKE's Keygen and Exchange
\cite[Sections 4.1--4.4, Algorithms 1--3]{mike2026} and their relation to
the module action in~\eqref{eq:mike-shared-fourfold}.

\noindent\textbf{Keygen.} Fix a chain exponent $3\leq e\leq f-2$ and
MIKE's Montgomery model $E_{M,0}/\mathbb F_p$, with its
$\mathbb F_p$-isomorphism $\epsilon:E_{M,0}\to E'_0$.
The fixed basis $(P_0,Q_0)$ of $E_{M,0}[2^f]$ satisfies
$[2^{f-1}]Q_0=(0,0)$ and
\[
 [2^{f-1}]\epsilon(P_0)=(1,0),\qquad
 [2^{f-1}]\epsilon(Q_0)=(-1,0).
\]
Alice samples
$x_A\in\mathbb Z/2^e\mathbb Z$ with $x_A\equiv3\pmod8$ and computes
$K_A=[2^{f-e}](P_0+[x_A]Q_0)$ and $E_A=E_{M,0}/\langle K_A\rangle$.
Via $\epsilon$, this defines $\varphi_A$, evaluated through elliptic-curve
$2$- and $4$-isogeny steps. Alice publishes the largest Montgomery
coefficient among the models of $E_A$ and $E_A^\sigma$ under MIKE's
canonical ordering~\cite{mike_c2026}, described in
Section~\ref{sec:ec-normalization}. Her secret key is $x_A$; Bob obtains
$x_B,E_B$ and $\varphi_B$ analogously.

The figure's maps $F_A:W'(E_B)^2\to X_{AB}$ and
$F_B:W'(E_A)^2\to X_{AB}$ arise from the module actions; the implementation
evaluates $\widehat F_A:W(E_B)^2\to X_{AB}$, or its counterpart
$\widehat F_B$ from $W(E_A)^2$, using~\cite[Theorem 4.1]{mike2026}.

\noindent\textbf{Exchange.} Alice validates Bob's public curve, constructs
a basis of $E_B[2^{e+2}]$ and uses it with $x_A$ to obtain torsion points
$T_1,\ldots,T_4$ on $W(E_B)^2$ whose multiples $[4]T_i$ generate
$\ker\widehat F_A$. Three gluing steps combine the elliptic factors,
followed by generic four-dimensional theta-isogeny steps to $X_{AB}$.
Preparation uses $\mathbb F_{p^2}$; the theta chain uses $\mathbb F_p$.
Under MIKE's nonvanishing assumptions, the $[i]$ symmetry reduces the
generic chain to two tracked points~\cite[Theorem E.1]{mike2026}.

The theta chain produces the final fourfold $X_{AB}$ through its theta
null point, the image of its identity $0_{X_{AB}}$ in level-two theta
coordinates. Take a representative $a\in\mathbb F_p^{16}\setminus\{0\}$
so that $\theta^{X_{AB}}(0_{X_{AB}})=(a_0:\cdots:a_{15})$.
MIKE computes ten quadratic invariants $I_0(a),\ldots,I_9(a)$ from
these entries~\cite[Definition 4.2]{mike2026}, with
$I_0(a)=(a_0+a_6+a_9+a_{15})^2$.

The vectors $a$ and $\lambda a$ represent the same theta null point for
$\lambda\in\mathbb F_p^\times$. Since the invariants are quadratic,
$I_\nu(\lambda a)=\lambda^2I_\nu(a)$ for $0\leq\nu\leq9$.
When $I_0(a)\ne0$, dividing by $I_0(a)$ therefore cancels this
common scale. Different adapted theta structures on isomorphic fourfolds
can still permute the nine normalized values $I_\nu(a)/I_0(a)$,
$1\leq\nu\leq9$, while fixing the position of $I_0$
\cite[Theorem 4.2]{mike2026}. MIKE removes this ordering dependence by
computing the Newton sums
\begin{equation*}
 s_r=\sum_{\nu=1}^{9}\left(\frac{I_\nu(a)}{I_0(a)}\right)^r,
 \qquad 1\leq r\leq5.
\end{equation*}
Each sum is unchanged by a permutation of its nine terms. Alice and Bob
thus obtain the same values from their isomorphic final fourfolds, even
when their coordinate representatives differ. The first sum is the
constant $s_1=3$, so only $(s_2,s_3,s_4,s_5)$ is retained
\cite[Algorithm 3]{mike2026}. The reference C byte API uses
$2I_\nu/I_0$ in the sums, encodes the resulting four field elements
$(2^2s_2,2^3s_3,2^4s_4,2^5s_5)$, and hashes their encoding with SHA3-256
to obtain the shared key~\cite{mike_c2026}.

\subsection{The AVX-512 Instruction Set and SIMD Organization}
\label{sec:simd-organization}

In 64-bit mode, AVX-512 provides thirty-two 512-bit \texttt{ZMM} registers,
each with eight 64-bit lanes. The IFMA instructions
\texttt{VPMADD52LUQ}/\texttt{VPMADD52HUQ} multiply unsigned 52-bit inputs
and accumulate the low or high 52 product bits into 64-bit lanes
\cite{intel_sdm}. AVX-512VBMI's \texttt{VPMULTISHIFTQB} selects eight-bit
windows at specified offsets within each lane; selected field-arithmetic routines
combine it with masks for carry extraction~\cite{intel_sdm}.

The implementation also uses AVX-512VL for narrower vectors.
Table~\ref{tab:intel-amd-ifma} reports measurements for 512-bit
register forms on Tiger Lake and Zen~5.
It gives latency ranges across vector operands, accumulator latency
for IFMA, and mask-to-destination latency in parentheses for
\texttt{VPBLENDMQ}. CPI gives reciprocal throughput measured with
distinct source registers. Slashes separate alternative ports or pipes.

\noindent\textbf{SIMD organization.} Following AVXSIKE~\cite{TCHES:CFGR22},
we describe a curve or theta computation by a $(w\times x\times y\times z)$-way
schedule. Here $w$ counts independent curve- or theta-level groups, $x$
the $\mathbb F_{p^2}$ operations per group, $y$ the exposed $\mathbb F_p$
product, square or coordinate slots per extension-field operation, and $z$
the 64-bit lanes per prime-field slot. A fully occupied ZMM register has $wxyz=8$. These factors describe parallelism within one Keygen
or Exchange.

For field arithmetic we leave $w=1$ implicit in the layouts of
Fig.~\ref{fig:field-simd-layouts}. Theta computations over $\mathbb F_p$
use $x=1$. For example, $(1\times1\times8\times1)$ exposes eight
coordinate products of one point.

\section{Finite-Field Arithmetic}
\label{sec:finite-field}

MIKE uses $\mathbb F_{p^2}$ in EC computations and $\mathbb F_p$ in the
four-dimensional theta chain. All field operations described in this
section have constant-time implementations. We write $M,S,A,Z$ for the
costs of a prime-field multiplication, squaring, addition or subtraction,
and zero test, respectively.

\begin{samepage}
\subsection{Prime-Field Arithmetic}
\label{sec:radix-montgomery}

Let $w_{\mathrm{limb}}$ denote the limb width and $L$ the number of
limbs. Set $B=2^{w_{\mathrm{limb}}}$ and the Montgomery radix $R=B^L$.
For Montgomery reduction (REDC)~\cite{montgomery1985}, we use
the sparse prime representation
\begin{equation}
 p=c2^f-1=KB^{L-1}-1,
 \label{eq:sparse-prime}
\end{equation}
where $K=c2^f/B^{L-1}$ is an integer.
A stored integer $X$ represents $a\in\mathbb F_p$ when $X\equiv aR\pmod p$.
\par
\end{samepage}
Table~\ref{tab:range-parameters} gives the radix and limb count.
Two radix-$2^{51}$ limbs can be added without exceeding IFMA's
52-bit input width. Radix-$2^{52}$ sums need carry propagation,
but for \texttt{p758\_41} this radix raises $R/p$ from about $3.12$
to $102300$, meeting the bounds of Section~\ref{sec:range-contracts-bias}.

\begin{table}[!t]
\centering
\caption{Prime-field representation parameters.}
\label{tab:range-parameters}
\footnotesize
\setlength{\tabcolsep}{3pt}
\begin{tabular}{lrrrrr}
\toprule
Parameter & $\lceil\log_2p\rceil$ & $w_{\mathrm{limb}}$ & $L$ & $K$ & $\lfloor R/p\rfloor$\\
\midrule
\texttt{p308\_633} & 318 & 51 & 7 & 2532 & 889336419306 \\
\texttt{p374\_117} & 381 & 51 & 8 & 15335424 & 146836488 \\
\texttt{p474\_593} & 484 & 51 & 10 & 19431424 & 115884446 \\
\texttt{p566\_77} & 573 & 51 & 12 & 2464 & 913879794515 \\
\texttt{p628\_317} & 637 & 51 & 13 & 20774912 & 108390341 \\
\texttt{p758\_41} & 764 & 52 & 15 & 44023414784 & 102300 \\
\bottomrule
\end{tabular}
\end{table}

Write a normalized stored integer as $X=\sum_{j=0}^{L-1}x_jB^j$ with
$0\leq x_j<B$. Figure~\ref{fig:field-simd-layouts} shows the 8-way
$\mathbb F_p$ layout in ZMM registers. The 4-way and 2-way interfaces
use YMM and XMM, respectively. Addition and subtraction use lane-wise
carry or borrow propagation and masked modular corrections.

\noindent\textbf{Multiplication and squaring.}
For $T=XY$, Montgomery reduction evaluates
$\operatorname{REDC}(T)=(T+mp)/R$, where
$m\equiv-Tp^{-1}\pmod R$ and $0\leq m<R$.
The sparse form~\eqref{eq:sparse-prime} gives
$-p^{-1}\equiv1+KB^{L-1}\pmod R$.
The lowest $L-1$ digits of $m$ therefore agree with those of $T\bmod R$.

Successive IFMAs on the same accumulator depend on one another, so we
interleave the low and high accumulators of adjacent product columns
within the register budget. At peak issue rate, the latency and CPI in
Table~\ref{tab:intel-amd-ifma} require $\lceil4/1\rceil=4$ independent
accumulators on Tiger Lake and $\lceil3/0.5\rceil=6$ on Zen~5.

Numerical experiments guided the choice of integer product schedules.
On Tiger Lake, the $L=7,8,15$ paths accumulate direct product columns
with sparse reduction terms before propagating carries. For
$L=10,12,13$, one level of Karatsuba multiplication
\cite{brentzimmermann2010} replaces four half-size products with three
and recombines them before reduction. On Zen~5, 8-way $\mathbb F_p$
multiplication uses direct columns for all six parameters, trading more
limb products for avoiding recombination. Squaring on both processors
computes each off-diagonal product once and doubles it. The Zen~5
squaring schedule groups four adjacent columns.

Table~\ref{tab:intel-amd-ifma} also explains the choice of carry
extraction instructions. On Tiger Lake, \texttt{VPMULTISHIFTQB} and a
mask leave \texttt{p0} available for IFMA, while the one-cycle
\texttt{VPSRLQ} is preferable when carry latency is critical. On Zen~5,
\texttt{VPSRLQ} can run alongside IFMA on separate pipes
\cite[Section~2.11]{amd2024zen5}, so 8-way multiplication and squaring
use right shifts for carry extraction.

Internal 8-way $\mathbb F_p$ multiplication and squaring map normalized
$[0,32p)$ inputs to normalized $[0,2p)$ outputs. Canonical interfaces accept
$[0,8p)$ inputs and finish with a masked subtraction of $p$. These bounds
follow from Section~\ref{sec:range-contracts-bias}.

\noindent\textbf{Inversion and square roots.}
Batched inversion uses SIMD products and one scalar, fixed-iteration
binary GCD inversion~\cite{pornin2020inversion}. Zero inputs are replaced
by one and restored to zero in the output. Since $p\equiv3\pmod4$,
square-root extraction computes $a^{(p+1)/4}$ and verifies it by squaring.

\subsection{Extension-Field Arithmetic}
\label{sec:field-kernels-layouts}

Write $\mathbb F_{p^2}=\mathbb F_p[i]/(i^2+1)$ and
$a=a_0+a_1i$, $b=b_0+b_1i$ with $a_0,a_1,b_0,b_1\in\mathbb F_p$.
In Fig.~\ref{fig:field-simd-layouts}, $x_{k,j}$ denotes limb $j$ of
the $k$th prime-field value, and $a_{r,j}$ denotes limb $j$ of
component $a_r$, with the same notation for $b,\ldots,h$.
The segmented row uses $0\leq j<G$ and pads limb indices at least $L$
with zeros. We use this layout for EC doubling in the five larger
parameter sets and the compact layout for \texttt{p308\_633}, where
it gave lower complete-Keygen latency.

\begin{figure}[!t]
\centering
\begin{tikzpicture}[x=22pt,y=13pt,font=\footnotesize]
  \newcommand{\fieldlayoutrow}[4]{%
    \node[anchor=east,inner sep=0pt] at (-.19,#1) {#2};
    \foreach \limb [count=\lane from 0] in {#4} {
      \pgfmathtruncatemacro{\shaded}{mod(floor(\lane/#3),2)}
      \ifnum\shaded=1\relax
        \fill[black!10] (\lane,{#1-.46}) rectangle ({\lane+1},{#1+.46});
      \fi
      \draw[black!65,line width=.35pt]
        (\lane,{#1-.46}) rectangle ({\lane+1},{#1+.46});
      \node[inner sep=0pt] at ({\lane+.5},#1) {$\limb$};
    }
  }
  \node[anchor=east,inner sep=0pt] at (-.19,.88) {64-bit lane};
  \foreach \lane in {0,...,7}
    \node[inner sep=0pt] at ({\lane+.5},.88) {$\lane$};

  \fieldlayoutrow{0}{$8\times1$}{1}
    {{x_{0,j}},{x_{1,j}},{x_{2,j}},{x_{3,j}},{x_{4,j}},{x_{5,j}},{x_{6,j}},{x_{7,j}}}
  \fieldlayoutrow{-1.15}{$8\times1\times1$ real}{1}
    {{a_{0,j}},{b_{0,j}},{c_{0,j}},{d_{0,j}},{e_{0,j}},{f_{0,j}},{g_{0,j}},{h_{0,j}}}
  \fieldlayoutrow{-2.07}{imaginary}{1}
    {{a_{1,j}},{b_{1,j}},{c_{1,j}},{d_{1,j}},{e_{1,j}},{f_{1,j}},{g_{1,j}},{h_{1,j}}}
  \fieldlayoutrow{-3.30}{$4\times2\times1$}{2}
    {{a_{0,j}},{a_{1,j}},{b_{0,j}},{b_{1,j}},{c_{0,j}},{c_{1,j}},{d_{0,j}},{d_{1,j}}}
  \fieldlayoutrow{-4.45}{$2\times2\times2$ compact}{2}
    {{a_{0,j}},{a_{1,j}},{b_{0,j}},{b_{1,j}},{a_{0,j}},{a_{1,j}},{b_{0,j}},{b_{1,j}}}
  \fieldlayoutrow{-5.45}{segmented}{4}
    {{a_{0,j}},{a_{0,j'}},{a_{1,j}},{a_{1,j'}},
     {b_{0,j}},{b_{0,j'}},{b_{1,j}},{b_{1,j'}}}
  \draw[black!75,line width=.65pt] (4,-3.99) -- (4,-4.91);
  \node[anchor=north east,inner sep=0pt] at (8,-6.10)
    {$j'=j+G,\quad G=\lceil L/2\rceil$};
\end{tikzpicture}
\caption{SIMD limb layouts for field arithmetic.}
\label{fig:field-simd-layouts}
\end{figure}

\noindent\textbf{Multiplication.}
For $(8\times1\times1)$ multiplication, we form three integer products
of the stored Montgomery components
\[
 P_0=a_0b_0,\qquad P_1=a_1b_1,\qquad
 P_+=(a_0+a_1)(b_0+b_1).
\]
We combine their coefficients as $P_0-P_1$ and $P_+-P_0-P_1$
before two sparse Montgomery reductions. The $(4\times2\times1)$
layout uses lane permutations to form direct and cross products.
At the limb level, both layouts use one level of integer Karatsuba
for the radix-$2^{51}$ parameters and direct products for
\texttt{p758\_41}. Its 4-way multiplication interleaves four product
columns. For $(2\times4\times1)$ multiplication, permuting the compact
inputs exposes $a_0b_0$, $a_1b_1$, $a_0b_1$ and $a_1b_0$ in one
register half and the four products of a second multiplication in the
other. Coefficients are combined before reduction.

\noindent\textbf{Squaring.}
One schedule forms the two integer products
\[
 (a_0+a_1)(a_0-a_1+sp),\qquad (2a_0)a_1,
\]
propagating carries in the factors before multiplying. The added
multiple of $p$ preserves the real part modulo $p$. We take $s=4$
for compact 2-way squaring and for 4-way squaring on the radix-$2^{51}$
parameters. Intel's 8-way path takes $s=8$, except for
\texttt{p308\_633} and \texttt{p758\_41}, where it uses symmetric
limb squaring. The 4-way \texttt{p758\_41} path also uses symmetry.

Zen~5's 8-way square accumulates $a_0^2$, $a_1^2$ and $a_0a_1$
directly from the normalized components for all six parameters.
Separate low and high accumulators expose up to six independent IFMA
chains per column. This avoids preparing derived factors at the cost
of potentially more IFMA instructions. The real difference and twice
the cross product are reduced separately.

Linear arithmetic acts componentwise. Inversion and square-root
reconstruction use the norm $a_0^2+a_1^2$, and a candidate square
root is checked by squaring.

\subsection{Operand Bounds and Montgomery Bias}
\label{sec:range-contracts-bias}

We postpone modular corrections using delayed
reduction~\cite{scott2017slothful}. For a positive integer $s$, define the
representative range $C_s=\{X\in\mathbb Z\mid 0\leq X<sp\}$.
The radix-$B$ limb bounds $0\leq x_j<B$ are imposed separately.
Carry propagation enforces these limb bounds, while conditional
subtraction tightens the integer range. Standard packed linear interfaces
use canonical components, while formula-internal steps use their stated
wider ranges. IFMA inputs fit 52 bits and accumulations fit 64-bit lanes.

\noindent\textbf{Montgomery bias.}
For $T\geq0$, the reduction of Section~\ref{sec:radix-montgomery} satisfies
\begin{equation}
 0\leq\operatorname{REDC}(T)<T/R+p.
 \label{eq:redc-bound}
\end{equation}
Let $a_0,a_1,b_0,b_1\in[0,sp)$ be the stored real and imaginary
components of the operands in Section~\ref{sec:field-kernels-layouts},
and put $q=s^2$. When $R>2qp$, the bias
\begin{equation}
 \Delta_q=pR-qp^2
 \label{eq:centered-bias}
\end{equation}
satisfies
\begin{equation*}
 \begin{aligned}
 0&<pR-2qp^2<a_0b_0-a_1b_1+\Delta_q<pR,\\
 0&\leq a_0b_1+a_1b_0<2qp^2<pR.
 \end{aligned}
\end{equation*}
By~\eqref{eq:redc-bound}, both reduced components lie in $C_2$ and are
ready for any subsequent operation that accepts that range.
As a multiple of $p$, the bias $\Delta_q$ preserves the real component
modulo $p$.
For 2-way and 4-way $\mathbb F_{p^2}$ multiplication we take $s=4$,
which gives $q=16$. The 8-way layout uses $s=8$ and $q=64$.

\begin{figure}[!t]
\centering
\includegraphics[width=0.5\columnwidth]{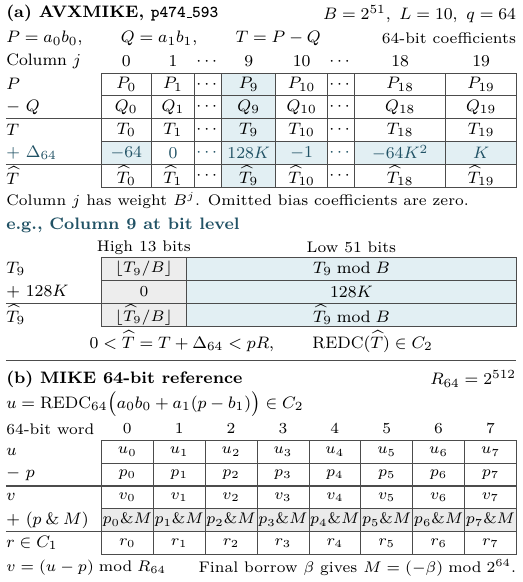}
\caption{Montgomery bias and conditional reduction.}
\label{fig:montgomery-bias}
\end{figure}

For comparison, using the bias $pR$ gives
$\operatorname{REDC}(a_0b_0-a_1b_1+pR)<2p+qp^2/R<3p$.
A conditional subtraction of $2p$ then brings the result into $C_2$.
Figure~\ref{fig:montgomery-bias} shows the addition of $\Delta_{64}$ to the
product coefficients for \texttt{p474\_593} and the conditional subtraction
of $p$ in the 64-bit reference~\cite{mike_c2026}.

Before the integer products in 8-way $\mathbb F_{p^2}$ multiplication, carry propagation normalizes
$a_0+a_1$ and $b_0+b_1$. At radix-$2^{51}$, the subsequent sums of
corresponding half-array limbs are at most $2(2^{51}-1)<2^{52}$ and fit
IFMA inputs. After REDC, each output limb lies in $[0,B)$.

\noindent\textbf{Squaring.}
For $a_0,a_1\in C_s$, both integer products of the two-product square
in Section~\ref{sec:field-kernels-layouts} are nonnegative. The real
product is below $\tfrac94s^2p^2$ by $a_0^2+sp\,a_0<2s^2p^2$ and
$sp\,a_1-a_1^2\leq s^2p^2/4$. The imaginary product is below $2s^2p^2$.
For $s\in\{4,8\}$, $R>144p$ (Table~\ref{tab:range-parameters}) gives
$C_2$ outputs with normalized limbs by~\eqref{eq:redc-bound}.
The same output bounds hold for the 8-way Zen~5 square by setting $b=a$
in the 8-way multiplication bounds. A final masked subtraction gives
canonical components when required.

\begin{remark}
During EC doubling~\eqref{eq:ec-resident-doubling} in the segmented
layout, sums and differences of $C_8$ point components enter squaring
in $C_{32}$, with $16p$ added to each difference component. Squaring
$a+bi$ uses $a-b+64p<96p$, within the prime-field multiplier's
$C_{128}$ input range. With $p+1=KB^{L-1}$, the parameter check for all
six sets gives
\begin{equation}
 2^{15}K<B \quad\Longrightarrow\quad R>2^{15}p.
 \label{eq:range-headroom}
\end{equation}
By~\eqref{eq:redc-bound}, $\operatorname{REDC}(T)<3p/2$ for
$0\leq T<(128p)^2$. After the last doubling in the sequence, carry
propagation and conditional subtractions of $4p$ and $2p$ restore
the point components to $C_2$.

In theta doubling~\eqref{eq:theta-doubling-circuit}, adding $16p$ to
Hadamard output coordinates $1,\ldots,15$ and propagating carries takes
normalized $C_2$ inputs to normalized $C_{32}$ outputs. The following
squares and products, including products with $C_{32}$ coefficients,
return normalized $C_2$ by~\eqref{eq:redc-bound} and~\eqref{eq:range-headroom}.
\end{remark}

\subsection{Field Benchmarks}
\label{sec:field-measurements}

Table~\ref{tab:mike-field-benchmarks} reports field timings for Level-III
FastMIKE using the serialized counter of Section~\ref{sec:performance}.
We take the median of run medians with prepacked Montgomery operands,
timing only the arithmetic and checking every output lane separately.
We divide the cycle count by the number of field operations per call
and compute speedup against the original C implementation's 64-bit
Broadwell assembly on the same processor. Vector timings end before
canonical correction, and scalar timings include it.

\begin{table*}[!t]
\centering
\fontsize{8}{9.6}\selectfont
\setlength{\tabcolsep}{3pt}
\renewcommand{\arraystretch}{1.10}
\caption{Finite-field arithmetic for Level-III FastMIKE.}
\label{tab:mike-field-benchmarks}
\begin{tabular}{@{}llcrrrrr@{}}
\toprule
\multicolumn{4}{c}{} & \multicolumn{2}{c}{Core i7-11800H}
& \multicolumn{2}{c}{Ryzen 7 9700X}\\
\cmidrule(lr){5-6}\cmidrule(l){7-8}
Operation & Instance & Vectorization & \#Inst.
& Cyc./inst. & Speedup & Cyc./inst. & Speedup\\
\midrule
\multirow{2}{*}{$\mathbb F_p$ multiplication} & \texttt{fp\_mul} (asm.) & $1$-way & 1 & 135.15 & $1.00\times$ & 89.54 & $1.00\times$ \\
 & \texttt{fp\_mul\_8x1w} & $(8\times1)$-way & 8 & 28.92 & $4.67\times$ & 17.23 & $5.20\times$ \\
\cmidrule(lr){1-8}
\multirow{2}{*}{$\mathbb F_p$ squaring} & \texttt{fp\_sqr} (asm.) & $1$-way & 1 & 97.31 & $1.00\times$ & 69.02 & $1.00\times$ \\
 & \texttt{fp\_sqr\_8x1w} & $(8\times1)$-way & 8 & 20.70 & $4.70\times$ & 10.85 & $6.36\times$ \\
\cmidrule(lr){1-8}
\multirow{5}{*}{$\mathbb F_{p^2}$ multiplication} & \texttt{fp2\_mul} (asm.) & $1$-way & 1 & 435.05 & $1.00\times$ & 326.53 & $1.00\times$ \\
 & \texttt{fp2\_mul\_8x1x1w} & $(8\times1\times1)$-way & 8 & 83.26 & $5.23\times$ & 51.92 & $6.29\times$ \\
 & \texttt{fp2\_mul\_4x2x1w} & $(4\times2\times1)$-way & 4 & 104.20 & $4.17\times$ & 67.58 & $4.83\times$ \\
 & \texttt{fp2\_mul\_2x4x1w} & $(2\times4\times1)$-way & 2 & 153.20 & $2.84\times$ & 127.35 & $2.56\times$ \\
 & \texttt{fp2\_mul\_2x2x2w} & $(2\times2\times2)$-way & 2 & 173.48 & $2.51\times$ & 129.00 & $2.53\times$ \\
\cmidrule(lr){1-8}
\multirow{5}{*}{$\mathbb F_{p^2}$ squaring} & \texttt{fp2\_sqr} (asm.) & $1$-way & 1 & 269.37 & $1.00\times$ & 200.02 & $1.00\times$ \\
 & \texttt{fp2\_sqr\_8x1x1w} & $(8\times1\times1)$-way & 8 & 61.51 & $4.38\times$ & 32.66 & $6.12\times$ \\
 & \texttt{fp2\_sqr\_4x2x1w} & $(4\times2\times1)$-way & 4 & 70.97 & $3.80\times$ & 45.49 & $4.40\times$ \\
 & \shortstack[l]{\texttt{fp2\_sqr\_2x2x2w}\\(compact)} & $(2\times2\times2)$-way & 2 & 133.77 & $2.01\times$ & 96.67 & $2.07\times$ \\
 & \shortstack[l]{\texttt{fp2\_sqr\_2x2x2w}\\(segmented)} & $(2\times2\times2)$-way & 2 & 105.64 & $2.55\times$ & 89.26 & $2.24\times$ \\
\bottomrule
\end{tabular}
\end{table*}

\section{Vectorized Elliptic-Curve Isogeny Chains}
\label{sec:ec-chains}

MIKE obtains its public curve through an EC isogeny chain followed by
curve normalization. During the chain, a doubling exposes independent
coordinate operations, and an isogeny can be evaluated at several saved
points together. The cost of these groups determines the cuts in our
adaptation of the strategy of~\cite[Section 4]{wen2026avx512}.
In the final normalization, we reorder the products that share an inversion.

\subsection{Vectorized EC Arithmetic and Chain Execution}
\label{sec:ec-execution}

The chain alternates kernel doubling blocks with isogeny construction and
saved-point evaluation.

\noindent\textbf{Montgomery $x$-only arithmetic.}
We use the Montgomery model
$E_{A:C}:y^2=x(x^2+(A/C)x+1)$, with $C\ne0$, and represent the
$x$-coordinate of a point $P$ by $(X:Z)$. The curve constants
$(C_{24},A_{24}^+)=(4C,A+2C)$ supply the usual doubling formulas
\cite{montgomery1987}. Writing
$U=(X+Z)^2$, $V=(X-Z)^2$ and $\Delta=U-V$, one doubling gives
\begin{equation}
 X_{[2]P}=U(C_{24}V),\qquad
 Z_{[2]P}=\Delta(C_{24}V+A_{24}^+\Delta).
 \label{eq:ec-resident-doubling}
\end{equation}
Within each doubling, we evaluate the two squares $U$ and $V$ together
in a 2-way $\mathbb F_{p^2}$ layout.
Write $\mathsf{xDBL}^{j}(R;E)$ for $j$ successive doublings of $R$ on $E$.
Point coordinates and curve constants retain the layouts of
Section~\ref{sec:field-kernels-layouts} throughout each doubling block.
Blocks return normalized $C_2$
coordinates under the bounds of Section~\ref{sec:range-contracts-bias}.

\noindent\textbf{Isogeny construction and batched evaluation.}
The operation $\mathsf{xISOG}_4(E,R_4)$ takes an order-four kernel point
and returns the codomain $E'$ together with three evaluation coefficients,
collected as $\boldsymbol c_4$. We store in $\mathcal F$ the ordered list
of kernel multiples whose images are needed by later steps.
The operation $\mathsf{xEVAL}_4(\mathcal F,\boldsymbol c_4)$ evaluates the
isogeny on the saved points in that list.

For $d=4a+r$ saved points, $0\leq r<4$, evaluation uses $a$ four-point
blocks and decomposes the remainder into two- and one-point blocks.
Each point has two $\mathbb F_{p^2}$ coordinates. The four-, two- and
one-point groups therefore process eight, four and two coordinates in
parallel, respectively.
For example, seven saved points use batches of four, two and one point
with the same construction coefficients. The evaluation cost $E(d)$
in Section~\ref{sec:ec-dp} includes broadcasting the coefficients and
rearranging the coordinates for these batches.

\noindent\textbf{Final curve normalization.}
Keygen supplies a point $R$ such that $[4]R$ generates the kernel.
With $e$ from Section~\ref{sec:mike-protocol}, write $\ell=e+2=2m_0$;
the input $R$ has order $4^{m_0}$. The routine performs $m_0-1$ explicit
degree-four isogeny constructions and uses the final order-four image to recover
the normalized curve~\cite{mike_c2026}. In the order of
Table~\ref{tab:range-parameters},
\[
 \begin{aligned}
 \ell&\in\{230,374,342,566,454,758\},\\
 m_0&\in\{115,187,171,283,227,379\}.
 \end{aligned}
\]
Write $\mathsf{NormalizeCurve}(E,R)$ for this final normalization. It selects the
canonical Montgomery coefficient as in Section~\ref{sec:ec-normalization},
returning failure $\bot$ if a candidate denominator is zero.

We follow the left-first traversal of~\cite[Section 4.1]{wen2026avx512}.
A subtree with $m$ leaves and cut $k$ saves its active point and doubles
it $2k$ times before entering the left subtree with $m-k$ leaves. The image
of the saved point starts the right subtree with $k$ leaves. The rightmost
leaf performs the final curve normalization with no saved points to evaluate.

\subsection{Dynamic Programming for EC Isogeny Chains}
\label{sec:ec-dp}
\label{sec:ec-reference-strategy}

We model the chain as an ordered strategy tree and select cuts by dynamic
programming using measured costs, following~\cite[Section 4.2]{wen2026avx512}
and the framework of De Feo, Jao and Pl{\^u}t~\cite{defeo2014strategies}.
The state $(m,d)$ records the number of leaves and the number of saved points,
with at most $h$ saved points. We measure $D(2k)$ for $2k$ consecutive
doublings and $E(d)$ for evaluating $d$ saved points with the 4/2/1-point
grouping of Section~\ref{sec:ec-execution}, including the layout costs.
Set $E(0)=0$.

Let $K$ be the fixed cost of constructing a degree-four isogeny.
Subtracting $mK+E(d)$ from the cost of a subtree with $m$ leaves gives
the reduced cost $F(m,d)$. A cut adds one saved point in the left
subtree and leaves the right subtree at depth $d$, giving
\begin{equation}
 \begin{aligned}
 F(1,d)&=0,\\
 F(m,d)&=\min_{1\leq k<m}\bigl[D(2k)+F(m-k,d+1)\\
 &\quad{}+E(d+1)+F(k,d)\bigr].
 \end{aligned}
 \label{eq:ec-stored-dp}
\end{equation}
A leaf allows $0\leq d\leq h$, and a non-leaf requires $d<h$.
Infeasible states have cost $+\infty$. With $N_{\rm EC}$ denoting the
fixed cost of the final curve normalization, the full chain costs
$F(m_0,0)+(m_0-1)K+N_{\rm EC}$. The rightmost leaf has no saved points,
so replacing its construction cost with $N_{\rm EC}$ leaves the optimal
cuts unchanged.

We fill the table in decreasing order of $d$ and increasing order of $m$,
using $O(hm_0^2)$ time and $O(hm_0)$ storage. Keygen reads the stored
minimizer $\mathsf{cut}[d,m]$. The reference-style strategy uses
$k=\lfloor m/2\rfloor$ with the same arithmetic.

\subsection{Reorganizing Multiplications in Curve Normalization}
\label{sec:ec-normalization}

Curve normalization is used at the end of Keygen and in the public-curve
check for Scholten's gluing in Exchange~\cite{mike_c2026}.
All operations here are over $\mathbb F_{p^2}$, with multiplication and
inversion costs $M_2$ and $I_2$. Let $(X:Z)$ represent an exact order-four
point $R\in E_*[4]$ with $[2]R\ne(0,0)$ on the curve $E_*$ being normalized.
Keygen supplies the point obtained at the end of its isogeny chain.
Exchange doubles an order-eight point used for gluing. MIKE sets
$(x_0:z_0)=(X:Z)$ and forms~\cite{mike_c2026}
\begin{equation*}
 (x_1:z_1)=(X+Z:X-Z),\quad
 (x_2:z_2)=(iX+Z:X+iZ),
\end{equation*}
where $i^2=-1$. For $0\leq j<3$, it computes
\begin{equation*}
 n_j=2(x_j^4+z_j^4),\qquad d_j=x_j^4-z_j^4.
\end{equation*}
The routine rejects if any $d_j=0$ and otherwise computes $a_j=n_j/d_j$.
Both calls select the maximum among
$\pm a_0,\pm a_1,\pm a_2$ and their Frobenius conjugates. MIKE's encoded
ordering compares the imaginary part first, then the real part, with
components in $[0,p)$.

\begin{figure}[!t]
\centering
\begin{tikzpicture}[schedule]
  \node[font=\footnotesize] at (1.24,.55) {Reference path for $a_0$};
  \node[font=\footnotesize] at (5.25,.55) {Batched products for all $a_j$};
  \node[operands] (oldr) at (1.24,0) {$r=q^{-1}$};
  \node[operands] (old1) at (1.24,-1.13) {$rd_2$};
  \node[operands] (old2) at (1.24,-2.21) {$(rd_2)d_1$};
  \node[operands] (old3) at (1.24,-3.30) {$n_0((rd_2)d_1)$};
  \draw[dependency] (oldr) -- (old1);
  \draw[dependency] (old1) -- (old2);
  \draw[dependency] (old2) -- (old3);
  \simdproduct{p0}{3.25}{0}{d_1}{d_2}{b_0}
  \simdproduct{p1}{4.35}{0}{d_0}{d_2}{b_1}
  \simdproduct{p2}{5.45}{0}{d_0}{d_1}{b_2}
  \simdgroup{2.9}{0}{7.55}{4}
  \simdproduct{q0}{3.25}{-1.13}{d_0}{b_0}{q}
  \simdproduct{q1}{4.35}{-1.13}{n_0}{b_0}{c_0}
  \simdproduct{q2}{5.45}{-1.13}{n_1}{b_1}{c_1}
  \simdproduct{q3}{6.55}{-1.13}{n_2}{b_2}{c_2}
  \simdgroup{2.9}{-1.13}{7.55}{4}
  \node[draw,rounded corners=1.5pt,inner sep=2pt] (inv) at (3.25,-2.21) {$r=q^{-1}$};
  \draw[dependency] (q0-out) -- (inv);
  \simdproduct{r0}{4.35}{-3.30}{c_0}{r}{a_0}
  \simdproduct{r1}{5.45}{-3.30}{c_1}{r}{a_1}
  \simdproduct{r2}{6.55}{-3.30}{c_2}{r}{a_2}
  \simdgroup{2.9}{-3.30}{7.55}{4}
  \simdreuse{p0}{q0}
  \simdreuse{p0}{q1}
  \simdreuse{p1}{q2}
  \simdreuse{p2}{q3}
  \simdreuse{q1}{r0}
  \simdreuse{q2}{r1}
  \simdreuse{q3}{r2}
  \draw[dependency,rounded corners=1.5pt] (inv.south) |- (r0-in.west);
\end{tikzpicture}
\caption{Multiplication schedule for curve normalization.}
\label{fig:ec-normalization-simd}
\end{figure}
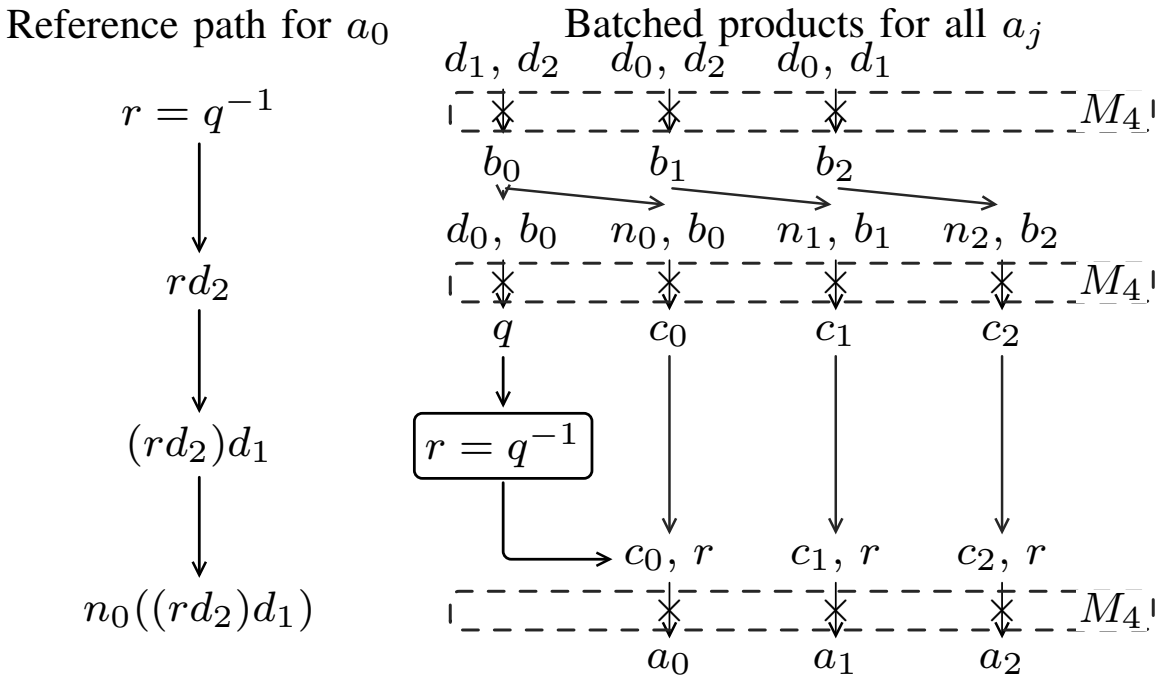

The reference uses simultaneous inversion, at a cost of $9M_2+I_2$
\cite[Section 10.3.1]{montgomery1987}\cite{mike_c2026}. The left path
in Fig.~\ref{fig:ec-normalization-simd} shows the three dependent
products needed to obtain $a_0$ after computing $r=(d_0d_1d_2)^{-1}$.
On the right, the three numerator products $c_j$ share a call with
the total denominator $q$. They are available when the inversion
returns $r$, so the next call returns $c_jr=n_j/d_j$. The extra product raises the
cost to $10M_2+I_2$ and reduces the longest multiplication chain after
inversion from three to one. The same zero-denominator test applies
because $q=d_0d_1d_2$.
In the multiplication diagrams, a box labeled $M_w$ groups up to $w$
independent field products.

\section{Vectorized Four-Dimensional Theta Isogeny Chains}
\label{sec:theta-chains}

In the four-dimensional chain, we pack the coordinates of one point
for doubling and evaluation. The products used to prepare doubling
coefficients and construct the codomain have different dependencies.
We group independent products in each of these calculations, then choose
cuts that account for their measured costs and for coefficient reuse.
We use MIKE's isogenies and theta structures~\cite[Appendices E and F]{mike2026}.
Throughout this section $F=\mathbb F_p$ has odd characteristic.

\subsection{Chain Structure and Required Coefficients}
\label{sec:theta-coordinate-scheduling}

Consider an isogeny step $f:\mathcal A\to\mathcal B$ and a point
$X\in\mathcal A$ with theta coordinates $\theta^{\mathcal A}(X)$ as in
Section~\ref{sec:representations}. The dual theta coordinates are
$\widetilde\theta^{\mathcal A}(X)=H\theta^{\mathcal A}(X)$, where $H=H_{16}$
is the unnormalized Hadamard matrix~\cite{dartois2025thesis,mike2026} given by
\[
 H_1=(1),\qquad
 H_{2n}=\begin{pmatrix}H_n&H_n\\H_n&-H_n\end{pmatrix},
 \qquad n=1,2,4,8.
\]
Following MIKE, $\odot$ denotes entry-wise multiplication. Powers and
inverses are also entry-wise.

MIKE's extra automorphism $[i]$, whose square is $[-1]$, fixes the identity
and permutes its theta coordinates. As a result, both the theta null point
and the dual theta null point admit ten-entry representations~\cite[Lemma H.5]{mike2026}.
For a compressed vector $n\in F^{10}$, the expansion map
$\mathcal E:F^{10}\to F^{16}$ has $(\mathcal E n)_j=n_{\kappa_j}$, where
\begin{equation}
 \kappa=(0,1,2,3,2,4,5,6,1,7,4,8,3,8,6,9).
 \label{eq:null-expansion}
\end{equation}
Compression $\mathcal C:F^{16}\to F^{10}$ selects positions
$(0,1,2,3,5,6,7,9,11,15)$. Thus $H_c=\mathcal C H\mathcal E$ performs
expansion, Hadamard transformation and compression. Writing $\mathrm{Id}_m$ for
the $m\times m$ identity matrix, these maps satisfy
\begin{equation*}
 \mathcal C\mathcal E=\mathrm{Id}_{10},\qquad H\mathcal E=\mathcal E H_c,\qquad H_c^2=16\mathrm{Id}_{10}.
\end{equation*}
Write $\widetilde\theta^{\mathcal A}(0_{\mathcal A})=\mathcal E n_{\mathcal A}$, with $n_{\mathcal A}\in F^{10}$
the compressed dual theta null vector. General points retain sixteen
entries in either theta coordinate system.
When all entries of $n_{\mathcal A}$ are nonzero, store the inverse dual theta null point
in a ten-entry coefficient vector $b_{\mathcal A}$ satisfying
\begin{equation}
 (b_{\mathcal A,0}:\cdots:b_{\mathcal A,9})=(n_{\mathcal A,0}^{-1}:\cdots:n_{\mathcal A,9}^{-1}).
 \label{eq:inverse-dual-null-definition}
\end{equation}
Then $\mathcal E b_{\mathcal A}$ represents MIKE's
$\widetilde\theta^{\mathcal A}(0_{\mathcal A})^{\odot-1}$, which can be computed by products
up to a common nonzero scale.

Write $\mathsf S(x)=x^{\odot2}$ and $\mathsf M_v(x)=v\odot x$.
Doubling in dual coordinates uses two ten-entry coefficient vectors
$c_0,c_1$ depending only on $\mathcal A$, reused across successive doublings.
With their preparation from Section~\ref{sec:projective-reciprocals},
MIKE's formula~\cite[Appendix E.1]{mike2026} is
\begin{equation}
 \mathcal D_{c_0,c_1}
 =\mathsf M_{\mathcal E c_0}\circ H\circ\mathsf M_{\mathcal E c_1}\circ\mathsf S\circ H\circ\mathsf S,
 \label{eq:theta-doubling-circuit}
\end{equation}
Evaluating $f$ at $X$ requires the inverse dual theta null point $b_{\mathcal B}$
of the codomain $\mathcal B$. With $b=b_{\mathcal B}$, applying $\Phi_b$ to $\theta^{\mathcal A}(X)$
gives a representative of the image's dual coordinates
$\widetilde\theta^{\mathcal B}(f(X))$, where
\begin{equation}
 \Phi_b=\mathsf M_{\mathcal E b}\circ H\circ\mathsf S.
 \label{eq:theta-evaluation-circuit}
\end{equation}
For input $\widetilde\theta^{\mathcal A}(X)$ in dual coordinates, use $\Phi_b\circ H$.
To obtain the coordinates $\theta^{\mathcal B}(f(X))$ of the image,
apply $H$ to the output~\cite[Appendix E.1]{mike2026}.
These conversions are inverse projectively because $H^2=16\mathrm{Id}_{16}$.
Before conversions, general-point doubling and evaluation
cost $32S+32M+128A$ and $16S+16M+64A$, respectively.

For each entry-wise multiplication or squaring, we process the 16
coordinates of one point in two 8-way $\mathbb F_p$ calls. Each doubling
depends on the preceding one, and we pass the result to the next doubling
in the same packed layout.

\noindent\textbf{The initial gluing steps.}
For the public curve $E/\mathbb F_{p^2}$, the explicit chain starts at
$W(E)^2$. The first three steps have the product structure
\begin{equation}
 W(E)^2\xrightarrow{\Gamma\times\Gamma}W'(E)^2
 \xrightarrow{\varphi_U\times\varphi_V}S_U\times S_V
 \xrightarrow{F_3}\mathcal A_{\rm glue},
 \label{eq:gluing-stages}
\end{equation}
in MIKE's coordinate ordering~\cite[Appendices F.2--F.5]{mike2026}.
Here $\Gamma$ is Scholten's gluing~\cite{duparc2025superglue};
$\varphi_U,\varphi_V$ are surface isogenies with codomains $S_U,S_V$.
The last map couples these surfaces into the Weil-type fourfold
$\mathcal A_{\rm glue}$. Every object in~\eqref{eq:gluing-stages} has dimension four;
the first two maps use two-dimensional components~\cite{dartois2024theta}.
The generic chain then tracks two points lying above the kernel, as in
Section~\ref{sec:mike-protocol}. The dual theta null point
$\widetilde\theta^{\mathcal A_{\rm glue}}(0_{\mathcal A_{\rm glue}})$ has fixed zero coordinates.
We therefore prepare separate coefficients for doubling and point evaluation,
as described in Section~\ref{sec:inverse-null-coefficients}.

\subsection{Projective Inversion and Coefficient Preparation}
\label{sec:projective-reciprocals}
\label{sec:inverse-null-coefficients}

\begin{figure*}[!t]
\centering
\begin{minipage}[t]{.48\textwidth}
\vspace{0pt}\centering
\begin{tikzpicture}[schedule]
  \simdstackoperands
  \node[anchor=west,font=\footnotesize] at (-.13,.15) {(a) Reference C \quad $26M$};
  \node[anchor=west] at (-.13,-.28) {$L_0=x_0 \xrightarrow{\times x_1} L_1 \xrightarrow{\times x_2} L_2 \;\cdots\; L_7 \xrightarrow{\times x_8} L_8$};
  \node[anchor=west] at (-.13,-.71) {$R_0=1 \xrightarrow{\times x_9} R_1 \xrightarrow{\times x_8} R_2 \;\cdots\; R_8 \xrightarrow{\times x_1} R_9$};
  \node[anchor=west] at (-.13,-1.14) {$\mathcal I_0=R_9,\qquad \mathcal I_i=L_{i-1}R_{9-i}\quad(1\leq i\leq9)$};
  \node[anchor=east] at (7.95,-.28) {$8M$};
  \node[anchor=east] at (7.95,-.71) {$9M$};
  \node[anchor=east] at (7.95,-1.14) {$9M$};
  \begin{scope}[yshift=-27mm]
    \node[anchor=west,font=\footnotesize] at (-.13,-1.63) {(c) With $x_1x_6=x_2x_8=x_3x_4$ \quad $16M$};
    \simdproduct{p0}{0.3}{-2.74}{x_1}{x_6}{k}
    \simdproduct{p1}{1.08}{-2.74}{x_0}{x_5}{u}
    \simdproduct{p2}{1.86}{-2.74}{x_7}{x_9}{v}
    \simdgroup{-0.12}{-2.74}{3.06}{4}
    \simdproduct{q0}{0.3}{-4.29}{u}{v}{uv}
    \simdproduct{q1}{1.08}{-4.29}{k}{u}{ku}
    \simdproduct{q2}{1.86}{-4.29}{k}{v}{kv}
    \simdgroup{-0.12}{-4.29}{3.06}{4}
    \simdproduct{r0}{0.3}{-5.84}{uv}{x_6}{r_1}
    \simdproduct{r1}{1.08}{-5.84}{uv}{x_1}{r_6}
    \simdproduct{r2}{1.86}{-5.84}{uv}{x_8}{r_2}
    \simdproduct{r3}{2.64}{-5.84}{uv}{x_2}{r_8}
    \simdproduct{r4}{3.42}{-5.84}{uv}{x_4}{r_3}
    \simdproduct{r5}{4.2}{-5.84}{uv}{x_3}{r_4}
    \simdproduct{r6}{4.98}{-5.84}{kv}{x_5}{r_0}
    \simdproduct{r7}{5.76}{-5.84}{kv}{x_0}{r_5}
    \simdproduct{r8}{6.76}{-5.84}{ku}{x_9}{r_7}
    \simdproduct{r9}{7.53}{-5.84}{ku}{x_7}{r_9}
    \simdgroup{-0.12}{-5.84}{6.36}{8}
    \simdgroup{6.49}{-5.84}{8.13}{2}
    \simdreuse{p0}{q1}
    \simdreuse{p2}{q0}
    \simdreuse{q0}{r0}
    \simdreuse{q1}{r8}
    \simdreuse{q2}{r6}
  \end{scope}
\end{tikzpicture}
\end{minipage}\hfill
\begin{minipage}[t]{.48\textwidth}
\vspace{0pt}\centering
\begin{tikzpicture}[schedule]
  \simdstackoperands
  \node[anchor=west] at (-.12,1.04) {(b) General inputs \quad $24M$};
  \simdproduct{gena0}{0.3}{0}{x_6}{x_7}{m_3}
  \simdproduct{gena1}{1.08}{0}{x_8}{x_9}{m_4}
  \simdgroup{-.12}{0}{1.67}{2}
  \simdproduct{genb0}{0.3}{-1.53}{m_3}{m_4}{m_5}
  \simdproduct{genb1}{1.08}{-1.53}{x_0}{x_1}{m_0}
  \simdproduct{genb2}{1.86}{-1.53}{x_2}{x_3}{m_1}
  \simdproduct{genb3}{2.64}{-1.53}{x_4}{x_5}{m_2}
  \simdgroup{-.12}{-1.53}{3.25}{4}
  \simdproduct{genc0}{0.3}{-3.06}{m_5}{m_0}{m_7}
  \simdproduct{genc1}{1.08}{-3.06}{m_1}{m_2}{m_6}
  \simdgroup{-.12}{-3.06}{1.67}{2}
  \simdproduct{gend0}{0.3}{-4.59}{m_6}{m_0}{m_8}
  \simdproduct{gend1}{1.08}{-4.59}{m_6}{m_5}{s_0}
  \simdproduct{gend2}{1.86}{-4.59}{m_7}{m_2}{s_1}
  \simdproduct{gend3}{2.64}{-4.59}{m_7}{m_1}{s_2}
  \simdgroup{-.12}{-4.59}{3.25}{4}
  \simdproduct{gene0}{0.3}{-6.12}{m_8}{m_4}{s_3}
  \simdproduct{gene1}{1.08}{-6.12}{m_8}{m_3}{s_4}
  \simdproduct{gene2}{1.86}{-6.12}{s_0}{x_1}{\mathcal I_0}
  \simdproduct{gene3}{2.64}{-6.12}{s_0}{x_0}{\mathcal I_1}
  \simdproduct{gene4}{3.42}{-6.12}{s_1}{x_3}{\mathcal I_2}
  \simdproduct{gene5}{4.2}{-6.12}{s_1}{x_2}{\mathcal I_3}
  \simdproduct{gene6}{4.98}{-6.12}{s_2}{x_5}{\mathcal I_4}
  \simdproduct{gene7}{5.76}{-6.12}{s_2}{x_4}{\mathcal I_5}
  \simdgroup{-.12}{-6.12}{6.36}{8}
  \simdproduct{genf0}{0.3}{-7.65}{s_3}{x_7}{\mathcal I_6}
  \simdproduct{genf1}{1.08}{-7.65}{s_3}{x_6}{\mathcal I_7}
  \simdproduct{genf2}{1.86}{-7.65}{s_4}{x_9}{\mathcal I_8}
  \simdproduct{genf3}{2.64}{-7.65}{s_4}{x_8}{\mathcal I_9}
  \simdgroup{-.12}{-7.65}{3.25}{4}
  \simdreuse{gena0}{genb0}
  \simdreuse{genb0}{genc0}
  \simdreuse{genb2}{genc1}
  \simdreuse{genc0}{gend2}
  \simdreuse{genc1}{gend1}
  \simdreuse{gend1}{gene2}
  \simdreuse{gend1}{gene3}
  \simdreuse{gend0}{gene0}
  \simdreuse{gene0}{genf0}
  \simdreuse{gene1}{genf2}
\end{tikzpicture}
\end{minipage}
\caption{Ten-coordinate projective inversion. (a) Reference C.
(b) General inputs. (c) Using theta null relations.}
\label{fig:theta-inversion-simd}
\end{figure*}
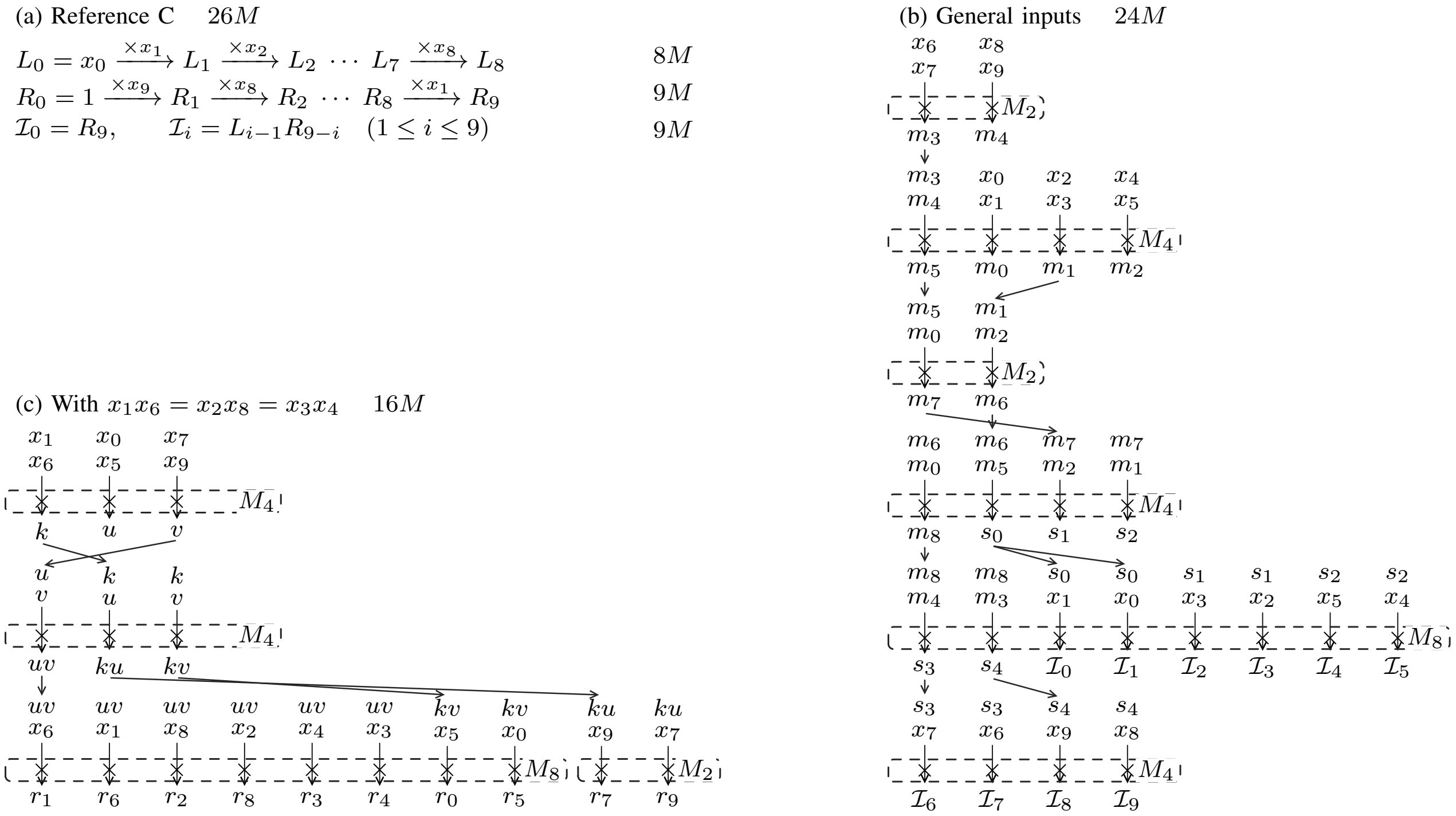

Projective inversion prepares doubling coefficients from $b_{\mathcal A}$ and also
occurs in gluing~\cite[Appendix F.5, Algorithm 7]{mike2026}.
For $x\in F^N$, define the polynomial map $\mathcal I:F^N\to F^N$ by
\begin{equation}
 \mathcal I_i(x)=\prod_{\substack{0\leq j<N\\j\ne i}}x_j,
 \qquad 0\leq i<N.
 \label{eq:cofactor-map}
\end{equation}
When all entries are nonzero,
$\mathcal I(x)=(\prod_jx_j)x^{\odot-1}$, so this polynomial map represents
entry-wise inversion up to a common nonzero factor.
With $b=b_{\mathcal A}$, MIKE prepares the coefficients as~\cite{mike_c2026}
\begin{equation}
 c_0=b,\qquad c_1=\mathcal I\bigl(H_c\mathsf S(\mathcal I(b))\bigr).
 \label{eq:coefficient-preparation}
\end{equation}
The first inversion recovers the dual theta null point, and the second
supplies the coefficient of the intermediate squares
in~\eqref{eq:theta-doubling-circuit}. The two product chains in
Fig.~\ref{fig:theta-inversion-simd}(a) show the reference computation
for ten coordinates. Each output combines the products before and after
its omitted coordinate. The $26M$ count includes two multiplications by one.

In Fig.~\ref{fig:theta-inversion-simd}(b), the two outputs for each pair
$(x_{2j},x_{2j+1})$ share $s_j$, the product of the eight inputs
outside that pair. Each output multiplies $s_j$ by the other entry in
its pair. Reusing these products gives the full inversion in $24M$.

\noindent\textbf{Inversion using theta null relations.}
Let $n\in F^{10}$ represent the compressed theta null point
$\theta^{\mathcal A}(0_{\mathcal A})$ or $\widetilde\theta^{\mathcal A}(0_{\mathcal A})$, with entries $n_0,\ldots,n_9$.
Substituting $x=\mathcal E n$ into MIKE's relations for the theta null point
\cite[Lemma H.5]{mike2026} gives $q_i(n)=0$, where the polynomial maps
$q_i:F^{10}\to F$ are
\begin{equation}
 \begin{aligned}
 q_1(n)&=n_1n_6-n_2n_8,&
 q_2(n)&=n_1n_6-n_3n_4,\\
 q_3(n)&=n_1^2+n_6^2-n_0n_7-n_5n_9,\\
 q_4(n)&=n_2^2+n_8^2-n_0n_5-n_7n_9,\\
 q_5(n)&=n_3^2+n_4^2-n_0n_9-n_5n_7.
 \end{aligned}
 \label{eq:null-quadrics}
\end{equation}
Suppose that $x\in F^{10}$ satisfies the first two null relations. Then
\begin{equation}
 x_1x_6=x_2x_8=x_3x_4=k.
 \label{eq:paired-product-relation}
\end{equation}
With~\eqref{eq:paired-product-relation}, one product supplies all three
equal pairs. Figure~\ref{fig:theta-inversion-simd}(c) shows how this
lets us compute the vector $r(x)=(r_0,\ldots,r_9)$ in three dependency
levels. In the last row, six outputs share $uv$, and the remaining
four use $ku$ or $kv$. All ten products are ready together and fit into
one 8-way and one 2-way call. For example, the $r_0$ lane computes
$x_5kv$. Its reference counterpart is $\mathcal I_0=x_5vk^3=k^2r_0$.
The same factorization yields
\begin{equation}
 \mathcal I_i(x)=k^2r_i(x)\qquad(0\leq i<10).
 \label{eq:inverse16-factor}
\end{equation}
This identity holds with zero coordinates as well; projective equivalence
of $r(x)$ and $\mathcal I(x)$ requires $k\ne0$.

\noindent\textbf{Coefficient preparation.}
The $16M$ formula requires both $b=b_{\mathcal A}$ and
$h=H_c\mathsf S(\mathcal I(b))$ to satisfy~\eqref{eq:paired-product-relation}.
We verify this for each input.
Let $q_i(n)=0$ for $1\leq i\leq5$ and all $n_i\ne0$.
For $b=\beta\mathcal I(n)$, $\beta\in F^\times$, and $P_n=\prod_i n_i$,
we have $d=\mathcal I(b)=\beta^9P_n^8n$. Thus $b$ satisfies
\eqref{eq:paired-product-relation} and $d$ satisfies all five relations~\eqref{eq:null-quadrics}.
Moreover, $b_1b_6\ne0$ because all $n_i$ are nonzero.
For $h=H_c\mathsf S(d)$, define
\[
 \begin{gathered}
 k_u=d_1d_6,\qquad k_v=d_2d_8,\qquad k_w=d_3d_4,
 \\
 \begin{aligned}
 A_3&=d_1^2+d_6^2+d_0d_7+d_5d_9,\\
 A_4&=d_2^2+d_8^2+d_0d_5+d_7d_9,\\
 A_5&=d_3^2+d_4^2+d_0d_9+d_5d_7.
 \end{aligned}
 \end{gathered}
\]
Direct expansion gives
\begin{equation}
 \begin{aligned}
 q_1(h)={}&4q_3(d)A_3-4q_4(d)A_4
              -16q_1(d)(k_u+k_v),\\
 q_2(h)={}&4q_5(d)A_5-4q_4(d)A_4
              -16q_1(d)(k_u+k_v)\\
           &+16q_2(d)(k_u+k_w).
 \end{aligned}
 \label{eq:hs-paired-closure}
\end{equation}
Since all $q_i(d)=0$, $h$ satisfies~\eqref{eq:paired-product-relation}.
Replacing $d$ by
$d'=r(b)=\alpha d$, $\alpha\in F^\times$, gives
$h'=H_c\mathsf S(d')=\alpha^2h$.
When $h'_1h'_6\ne0$, homogeneity gives
\begin{equation}
 r(h')=\gamma\mathcal I(h),\qquad\gamma\in F^\times.
 \label{eq:coefficient-scale}
\end{equation}
When the cancelled factors are nonzero, the two replacements give
$c_1'=r\bigl(H_c\mathsf S(r(b))\bigr)$, a common nonzero multiple of $c_1$,
while $c_0=b$ is unchanged. The two inversions cost $32M$ and
two zero tests, compared with $48M$ for the general formula above and $52M$ in
the reference. Each preparation uses $10S$. The Hadamard transform
costs $64A$ on sixteen coordinates and $34A$ with $H_c$ in the reference.

\begin{remark}
\label{rem:reciprocal-exceptions}
For inputs satisfying~\eqref{eq:paired-product-relation}, set $J(x)=r(x)$
and $\lambda(x)=k^{-2}$ when $k\ne0$, and set $J(x)=\mathcal I(x)$ and
$\lambda(x)=1$ otherwise. Then
\begin{equation}
 J(x)=\lambda(x)\mathcal I(x),\qquad\lambda(x)\in F^\times.
 \label{eq:inverse16-scale}
\end{equation}
The nonzero factor $\lambda(x)$ preserves all coordinate zero events.
In~\eqref{eq:coefficient-preparation}, the substitutions leave $c_0$
unchanged and rescale $c_1$ by a common nonzero factor.
Adopting MIKE's Heuristic E.1 for the generic-chain input distribution
\cite[Appendix E.2]{mike2026}, the substitutions therefore leave the
probability of a zero coefficient unchanged.
\end{remark}

\noindent\textbf{Gluing coefficients.}
The third gluing map $F_3:S_U\times S_V\to \mathcal A_{\rm glue}$ requires
two specialized inversions.

\begin{enumerate}
\item[1.] \emph{Doubling coefficients ($N=7$).}
The ten-entry inverse dual theta null vector of $\mathcal A_{\rm glue}$
has fixed zeros at positions $4,6,8$. We invert the other seven entries
and keep those three positions zero.
\item[2.] \emph{Point evaluation ($N=8$).}
The fixed zeros prevent use of the generic null coefficients for
evaluating $F_3$. MIKE uses the order-four image
$V_{\rm aux}=F_3(U_{\rm aux})$ of its first adapted order-eight point
$U_{\rm aux}\in S_U\times S_V$. Let
$\eta=\widetilde\theta^{\mathcal A_{\rm glue}}(V_{\rm aux})\in F^{16}$
represent its dual theta coordinates. Since
$\eta_{8i+j+4}=\eta_{8i+j}$ for $0\leq i<2$, $0\leq j<4$, we invert
\[
 x=(\eta_0,\eta_1,\eta_2,\eta_3,\eta_8,\eta_9,\eta_{10},\eta_{11}).
\]
Repeating entry $4i+j$ of $\mathcal I(x)$ at $8i+j$ and $8i+j+4$
gives $\eta^{\odot-1}$ up to a common nonzero factor.
\end{enumerate}

For a point $P\in S_U\times S_V$, write
$\theta_\pm=\theta^{S_U\times S_V}(P\pm U_{\rm aux})$ in MIKE's
compatible theta structure. By MIKE's evaluation formula
\cite[Appendices F.5--F.6, Algorithms 7 and 10]{mike2026}, the image
$\theta^{\mathcal A_{\rm glue}}(F_3(P))$ is represented by
$H(\theta_+\odot\theta_-)\odot\eta^{\odot-1}$.

\begin{figure}[!t]
\centering
\begin{tikzpicture}[schedule]
  \simdstackoperands
  \node[anchor=west,font=\footnotesize] at (-.12,{0 +1.04}) {(a) $N=7$ (doubling)};
  \simdproduct{g7p0}{0.3}{0}{x_0}{x_1}{t_0}
  \simdproduct{g7p1}{1.08}{0}{x_2}{x_3}{t_1}
  \simdproduct{g7p2}{1.86}{0}{x_4}{x_5}{t_2}
  \simdproduct{g7p3}{2.64}{0}{x_5}{x_6}{t_3}
  \simdproduct{g7p4}{3.42}{0}{x_4}{x_6}{t_4}
  \simdgroup{-0.12}{0}{6.36}{8}
  \simdproduct{g7m0}{0.3}{-1.56}{t_0}{t_1}{L}
  \simdproduct{g7m1}{1.08}{-1.56}{x_1}{t_1}{a_0}
  \simdproduct{g7m2}{1.86}{-1.56}{x_0}{t_1}{a_1}
  \simdproduct{g7m3}{2.64}{-1.56}{x_3}{t_0}{a_2}
  \simdproduct{g7m4}{3.42}{-1.56}{x_2}{t_0}{a_3}
  \simdproduct{g7m5}{4.2}{-1.56}{t_2}{x_6}{R}
  \simdgroup{-0.12}{-1.56}{6.36}{8}
  \simdproduct{g7r0}{0.3}{-3.12}{a_0}{R}{\mathcal I_0}
  \simdproduct{g7r1}{1.08}{-3.12}{a_1}{R}{\mathcal I_1}
  \simdproduct{g7r2}{1.86}{-3.12}{a_2}{R}{\mathcal I_2}
  \simdproduct{g7r3}{2.64}{-3.12}{a_3}{R}{\mathcal I_3}
  \simdproduct{g7r4}{3.42}{-3.12}{t_3}{L}{\mathcal I_4}
  \simdproduct{g7r5}{4.2}{-3.12}{t_4}{L}{\mathcal I_5}
  \simdproduct{g7r6}{4.98}{-3.12}{t_2}{L}{\mathcal I_6}
  \simdgroup{-0.12}{-3.12}{6.36}{8}
  \simdreuse{g7p1}{g7m1}
  \simdreuse{g7p2}{g7m5}
  \simdreuse{g7m1}{g7r0}
  \simdreuse{g7m5}{g7r0}
  \draw[reuse,rounded corners=1.5pt]
    (g7p3-out.south) -- (2.64,-.65) -- (6.78,-.65)
    |- ([yshift=5pt]g7r4-in.north) -- (g7r4-in.north);
  \node[anchor=west,font=\footnotesize] at (-.12,{-4.94 +1.04}) {(b) $N=8$ (evaluation)};
  \simdproduct{g8p0}{0.3}{-4.94}{x_0}{x_1}{t_0}
  \simdproduct{g8p1}{1.08}{-4.94}{x_2}{x_3}{t_1}
  \simdproduct{g8p2}{1.86}{-4.94}{x_4}{x_5}{t_2}
  \simdproduct{g8p3}{2.64}{-4.94}{x_6}{x_7}{t_3}
  \simdgroup{-0.12}{-4.94}{3.25}{4}
  \simdproduct{g8m0}{0.3}{-6.50}{t_0}{t_1}{L}
  \simdproduct{g8m1}{1.08}{-6.50}{x_1}{t_1}{a_0}
  \simdproduct{g8m2}{1.86}{-6.50}{x_0}{t_1}{a_1}
  \simdproduct{g8m3}{2.64}{-6.50}{x_3}{t_0}{a_2}
  \simdproduct{g8m4}{3.42}{-6.50}{x_2}{t_0}{a_3}
  \simdproduct{g8m5}{4.2}{-6.50}{t_2}{t_3}{R}
  \simdproduct{g8m6}{4.98}{-6.50}{x_5}{t_3}{a_4}
  \simdproduct{g8m7}{5.76}{-6.50}{x_4}{t_3}{a_5}
  \simdproduct{g8m8}{6.76}{-6.50}{x_7}{t_2}{a_6}
  \simdproduct{g8m9}{7.53}{-6.50}{x_6}{t_2}{a_7}
  \simdgroup{-0.12}{-6.50}{6.36}{8}
  \simdgroup{6.49}{-6.50}{8.13}{2}
  \simdproduct{g8r0}{0.3}{-8.06}{a_0}{R}{\mathcal I_0}
  \simdproduct{g8r1}{1.08}{-8.06}{a_1}{R}{\mathcal I_1}
  \simdproduct{g8r2}{1.86}{-8.06}{a_2}{R}{\mathcal I_2}
  \simdproduct{g8r3}{2.64}{-8.06}{a_3}{R}{\mathcal I_3}
  \simdproduct{g8r4}{3.42}{-8.06}{a_4}{L}{\mathcal I_4}
  \simdproduct{g8r5}{4.2}{-8.06}{a_5}{L}{\mathcal I_5}
  \simdproduct{g8r6}{4.98}{-8.06}{a_6}{L}{\mathcal I_6}
  \simdproduct{g8r7}{5.76}{-8.06}{a_7}{L}{\mathcal I_7}
  \simdgroup{-0.12}{-8.06}{6.36}{8}
  \simdreuse{g8p1}{g8m1}
  \simdreuse{g8p2}{g8m5}
  \simdreuse{g8m1}{g8r0}
  \simdreuse{g8m5}{g8r0}
  \simdreuse{g8p3}{g8m5}
  \simdreuse{g8m8}{g8r6}
  \simdreuse{g8m9}{g8r7}
\end{tikzpicture}
\caption{Multiplication schedules for the two gluing inversions.}
\label{fig:gluing-inversion-simd}
\end{figure}
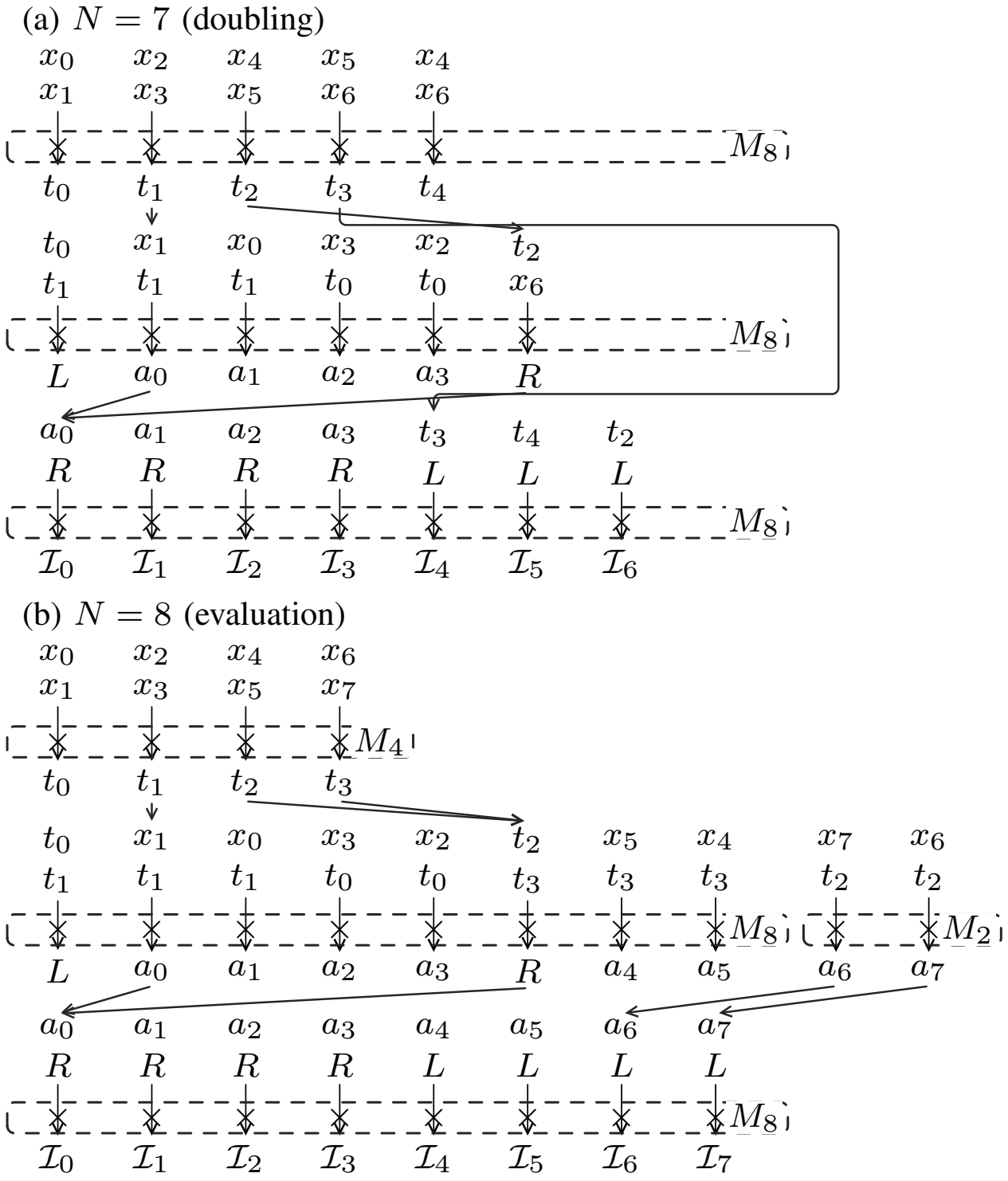

The reference computes~\eqref{eq:cofactor-map} from prefix and suffix
products. We split $x$ after the first four entries so that the products
within the two groups can be formed together. In
Fig.~\ref{fig:gluing-inversion-simd}, pair products give the group totals
$L$ and $R$ for the first four and remaining entries, respectively.
They also give the product $a_i$ of all entries in the group of $x_i$
except $x_i$ itself. The last row multiplies each such product by the
opposite group total.

The difference between the two cases is in the second group. With three
entries, its pair products can go straight to the last row. With four
entries, the products omitting one entry require a further multiplication.
In Fig.~\ref{fig:gluing-inversion-simd}(b), the two groups on the middle
row both take their inputs from the first row and from $x$. Both schedules
have three dependency levels and cost $18M$ and $22M$, compared with $17M$ and
$20M$ in the reference, respectively. The identities hold for any zero
pattern.

\subsection{Optimizing the HIIP Construction}
\label{sec:hiip-construction}

For the step $f:\mathcal A\to\mathcal B$, the ten-entry coefficient
vector $b_{\mathcal B}\in F^{10}$
represents the inverse dual theta null point of $\mathcal B$, as in
\eqref{eq:inverse-dual-null-definition}. MIKE constructs $b_{\mathcal B}$ from points
lying above the kernel by solving a hypercube inverse interpolation problem (HIIP)
\cite[Problem 3.1]{dartoisduparc2026}. Let
$(S_1,\ldots,S_4;T_1,\ldots,T_4)$ be a symplectic basis of $\mathcal A[8]$ adapted
to $f$, with $\ker(f)=\langle[4]T_1,\ldots,[4]T_4\rangle$.
Index coordinates by four-bit integers and set $\delta_m=2^{m-1}$ for $1\leq m\leq4$.
We use $\mathrm{xor}$ for bitwise exclusive OR, so
$j\mathbin{\mathrm{xor}}\delta_m$ is $j$ with bit $m-1$ flipped.
For $1\leq m\leq4$, denote the transformed coordinates of the $8$-torsion point
$T_m$ by
\begin{equation}
 \pi^{(m)}=H\mathsf S\bigl(\theta^{\mathcal A}(T_m)\bigr)\in F^{16}.
 \label{eq:hiip-known-lifts}
\end{equation}

The compatible theta structures give
$\pi_j^{(m)}=\rho_m\widetilde\theta_j^{\mathcal B}(0_{\mathcal B})y_j^{(m)}$, where
$y^{(m)}\in F^{16}$ represents $f(T_m)$ in dual coordinates.
For each $m$, $\rho_m\in F^\times$ is the common factor relating the chosen
projective representatives and is independent of $j$.
The image coordinates satisfy $y_j^{(m)}=y_{j\mathbin{\mathrm{xor}}\delta_m}^{(m)}$
\cite[Appendix E.1]{mike2026}. Under Heuristic E.1's nonvanishing
conditions, let $z\in F^{16}$ have entries
$z_j=\widetilde\theta_j^{\mathcal B}(0_{\mathcal B})^{-1}$. It satisfies
\[
 \pi_j^{(m)}z_j=\pi_{j\mathbin{\mathrm{xor}}\delta_m}^{(m)}z_{j\mathbin{\mathrm{xor}}\delta_m}.
\]
These HIIP edge relations connect ten vertices after repeated null entries
are identified; the $T_3,T_4$ edges suffice~\cite[Theorem E.1]{mike2026}.
We use the same interpolation relations and change the order in which
their products are formed.

Set $P=\pi^{(3)}$, $Q=\pi^{(4)}$ and
$\widetilde\theta^{\mathcal B}(0_{\mathcal B})=\mathcal E n_{\mathcal B}$, with
$n_{\mathcal B}=(n_{\mathcal B,0},\ldots,n_{\mathcal B,9})\in F^{10}$.
When $T_m$ is stored in dual coordinates, apply $H$ before~\eqref{eq:hiip-known-lifts} as in
Section~\ref{sec:theta-coordinate-scheduling}. Then $z_j=n_{\mathcal B,\kappa_j}^{-1}$
and the compressed output satisfies
\[
 ((\mathcal E b_{\mathcal B})_0:\cdots:(\mathcal E b_{\mathcal B})_{15})=(z_0:\cdots:z_{15}).
\]
Let $\&$ and $\sim$ denote bitwise AND and complement on four-bit indices.
The masks $j\mathbin{\&}\sim4$ and $j\mathbin{\&}\sim8$ clear the bits of
weights $4$ and $8$, respectively. For $0\leq j<16$, define the auxiliary
scalars by
\[
 U_{j\mathbin{\&}\sim4}=\rho_3y_j^{(3)},\qquad
 V_{j\mathbin{\&}\sim8}=\rho_4y_j^{(4)}.
\]
The symmetries of $y^{(3)},y^{(4)}$ give the same scalar for both indices
in each pair. Then
\begin{equation}
 P_j=n_{\mathcal B,\kappa_j}U_{j\mathbin{\&}\sim4},\qquad
 Q_j=n_{\mathcal B,\kappa_j}V_{j\mathbin{\&}\sim8}.
 \label{eq:hiip-parameterization}
\end{equation}
The identities below allow zero entries in this
parameterization, subject to $n_{\mathcal B,1}n_{\mathcal B,6}=n_{\mathcal B,3}n_{\mathcal B,4}$, which generic
MIKE inputs satisfy by~\eqref{eq:null-quadrics}.

The reference $25M$ computation~\cite[Algorithm 4]{mike2026} obtains
$A_1,\ldots,A_7$ by multiplying $A_0=P_{12}$ successively by the entries of
$(P_5,Q_1,P_9,P_{11},Q_{15},Q_{14},P_6)$. It obtains $B_6,\ldots,B_0$ from
$B_7=P_0$ using $(P_2,Q_6,Q_7,P_{15},P_{13},Q_9,P_1)$ in the same way.
It forms $P_8P_5$ alongside the initial chain products.
The output products are grouped by dependency level, with independent
products on each row:
\begin{equation*}
 \left\{
 \begin{aligned}
 O_8&=A_3B_3,&O_9&=A_4B_4,\\
 O_7&=A_2B_2,&O_6&=A_5B_5,\\
 O_1&=A_1B_1,&O_3&=(P_8P_5)B_1,&O_5&=A_6B_6,\\
 O_0&=A_7P_4,&O_2&=A_7B_7,&O_4&=A_0B_0.
 \end{aligned}
 \right.
\end{equation*}
The two chains cost $14M$ and the outputs $11M$. Under Heuristic E.1's
nonvanishing conditions, $O=(O_0,\ldots,O_9)$ represents $b_{\mathcal B}$.

\noindent\textbf{Common-factor elimination.}
Using fourteen intermediates $t_0,\ldots,t_{13}$, compute the ten outputs
in seven stages, with independent products on each row:
\begin{equation}
 \left\{
 \begin{alignedat}{4}
 t_0&=P_{13}P_{15},\;&t_1&=P_0P_2,\\
 t_2&=Q_9t_0,\;&t_3&=Q_6t_1,\\
 t_4&=P_1t_2,\;&t_5&=P_5t_3,\;&t_{12}&=P_8t_2,\;&t_{13}&=P_{12}t_3,\\
 t_6&=P_8t_4,\;&t_7&=P_{12}t_5,\;&C_3&=t_5t_{12},\;&C_4&=t_4t_{13},\\
 t_8&=Q_{14}t_6,\;&t_9&=Q_1t_7,\;&C_1&=t_2t_7,\;&C_6&=t_3t_6,\\
 t_{10}&=P_6t_8,\;&t_{11}&=P_9t_9,\;&C_5&=t_1t_8,\;&C_7&=t_0t_9,\\
 C_0&=P_4t_{10},\;&C_2&=P_0t_{10},\;&C_8&=P_{15}t_{11},\;&C_9&=P_{11}t_{11}.
 \end{alignedat}
 \right.
 \label{eq:hiip24-output}
\end{equation}
Substituting~\eqref{eq:hiip-parameterization} and using
$n_{\mathcal B,1}n_{\mathcal B,6}=n_{\mathcal B,3}n_{\mathcal B,4}$ gives
\begin{equation}
 O_i=Q_7C_i\qquad(0\leq i<10).
 \label{eq:hiip-common-factor}
\end{equation}
For $Q_7\ne0$, $C=(C_0,\ldots,C_9)$ and $O$ differ by a nonzero factor.
On nonvanishing MIKE inputs, both represent $b_{\mathcal B}$. Returning the reference
zero output when $Q_7=0$ preserves exactly the same zero-output event,
and hence its probability, on the stated domain.

\begin{remark}
\label{rem:hiip-exceptional-events}
With the theta null point representatives and image coordinates above, define
\[
 \mathrm{Bad}_{E.1}
 =\left\{\prod_{j=0}^{15}
   \left(\theta_j^{\mathcal B}(0_{\mathcal B})\widetilde\theta_j^{\mathcal B}(0_{\mathcal B})\prod_{m=1}^{4}y_j^{(m)}\right)=0\right\}.
\]

Heuristic E.1 assumes $\Pr(\mathrm{Bad}_{E.1})=O(1/p)$ under MIKE's input
distribution~\cite[Appendix E.2]{mike2026}. Since
$Q_j=\rho_4n_{\mathcal B,\kappa_j}y_j^{(4)}$ and $\rho_4\ne0$, we have
\begin{equation}
 \begin{gathered}
 Q_7=\rho_4 n_{\mathcal B,6}y_7^{(4)},\\
 \{Q_7=0\}=\{n_{\mathcal B,6}=0\}\cup\{y_7^{(4)}=0\}
 \subseteq\mathrm{Bad}_{E.1}.
 \end{gathered}
 \label{eq:hiip-guard-probability}
\end{equation}
\end{remark}

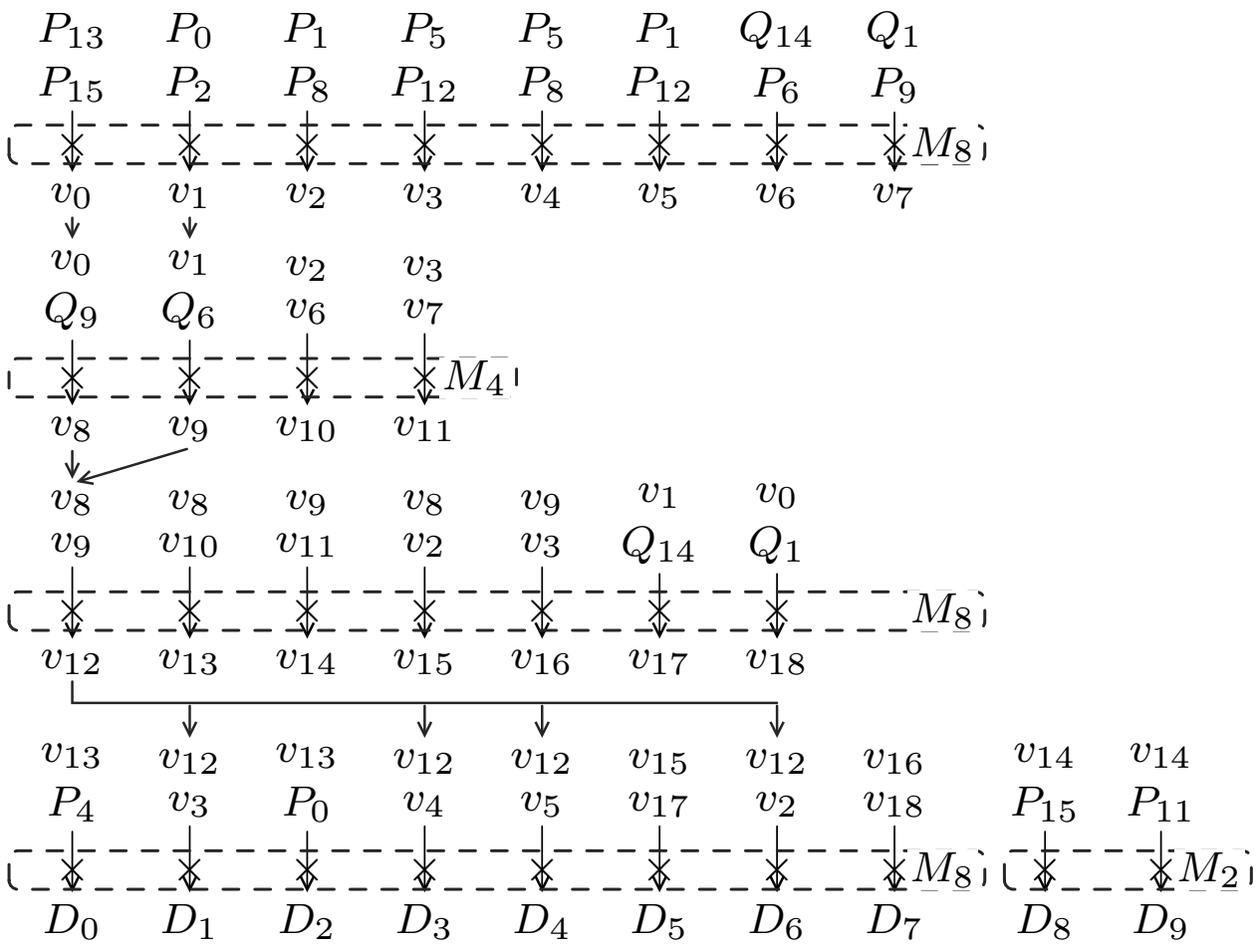
\begin{figure}[!t]
\centering
\begin{tikzpicture}[schedule]
  \simdstackoperands
  \simdproduct{a0}{0.3}{0}{P_{13}}{P_{15}}{v_{0}}
  \simdproduct{a1}{1.08}{0}{P_0}{P_2}{v_{1}}
  \simdproduct{a2}{1.86}{0}{P_1}{P_8}{v_{2}}
  \simdproduct{a3}{2.64}{0}{P_5}{P_{12}}{v_{3}}
  \simdproduct{a4}{3.42}{0}{P_5}{P_8}{v_{4}}
  \simdproduct{a5}{4.2}{0}{P_1}{P_{12}}{v_{5}}
  \simdproduct{a6}{4.98}{0}{Q_{14}}{P_6}{v_{6}}
  \simdproduct{a7}{5.76}{0}{Q_1}{P_9}{v_{7}}
  \simdgroup{-0.12}{0}{6.36}{8}
  \simdproduct{b0}{0.3}{-1.55}{v_0}{Q_9}{v_{8}}
  \simdproduct{b1}{1.08}{-1.55}{v_1}{Q_6}{v_{9}}
  \simdproduct{b2}{1.86}{-1.55}{v_2}{v_6}{v_{10}}
  \simdproduct{b3}{2.64}{-1.55}{v_3}{v_7}{v_{11}}
  \simdgroup{-0.12}{-1.55}{3.25}{4}
  \simdproduct{c0}{0.3}{-3.10}{v_8}{v_9}{v_{12}}
  \simdproduct{c1}{1.08}{-3.10}{v_8}{v_{10}}{v_{13}}
  \simdproduct{c2}{1.86}{-3.10}{v_9}{v_{11}}{v_{14}}
  \simdproduct{c3}{2.64}{-3.10}{v_8}{v_2}{v_{15}}
  \simdproduct{c4}{3.42}{-3.10}{v_9}{v_3}{v_{16}}
  \simdproduct{c5}{4.2}{-3.10}{v_1}{Q_{14}}{v_{17}}
  \simdproduct{c6}{4.98}{-3.10}{v_0}{Q_1}{v_{18}}
  \simdgroup{-0.12}{-3.10}{6.36}{8}
  \simdproduct{d0}{0.3}{-4.82}{v_{13}}{P_4}{D_{0}}
  \simdproduct{d1}{1.08}{-4.82}{v_{12}}{v_3}{D_{1}}
  \simdproduct{d2}{1.86}{-4.82}{v_{13}}{P_0}{D_{2}}
  \simdproduct{d3}{2.64}{-4.82}{v_{12}}{v_4}{D_{3}}
  \simdproduct{d4}{3.42}{-4.82}{v_{12}}{v_5}{D_{4}}
  \simdproduct{d5}{4.2}{-4.82}{v_{15}}{v_{17}}{D_{5}}
  \simdproduct{d6}{4.98}{-4.82}{v_{12}}{v_2}{D_{6}}
  \simdproduct{d7}{5.76}{-4.82}{v_{16}}{v_{18}}{D_{7}}
  \simdproduct{d8}{6.76}{-4.82}{v_{14}}{P_{15}}{D_{8}}
  \simdproduct{d9}{7.53}{-4.82}{v_{14}}{P_{11}}{D_{9}}
  \simdgroup{-0.12}{-4.82}{6.36}{8}
  \simdgroup{6.49}{-4.82}{8.13}{2}
  \simdreuse{a0}{b0}
  \simdreuse{a1}{b1}
  \simdreuse{b0}{c0}
  \simdreuse{b1}{c0}
  \draw[draw=black!85,line width=.47pt]
    (c0-out.south) -- (.30,-3.71) -- (4.98,-3.71);
  \foreach \x/\dst in {1.08/d1,2.64/d3,3.42/d4,4.98/d6}
    \draw[reuse] (\x,-3.71) -- (\dst-in.north);
\end{tikzpicture}
\caption{Multiplication schedule for the $29M$ HIIP construction.}
\label{fig:hiip-simd}
\end{figure}

\noindent\textbf{Multiplication depth.}
In~\eqref{eq:hiip24-output}, some outputs wait for products accumulated
over six successive levels. We form more products directly from $P$ and
$Q$ at the first level. In Fig.~\ref{fig:hiip-simd}, the paths from
$P_{13}P_{15}$ and $P_0P_2$ meet at $v_{12}$, which then supplies
$D_1,D_3,D_4$ and $D_6$. At the fourth level, the ten output products
form two independent groups. The schedule uses $29M$ and reduces the
multiplication depth from seven to four.
Expanding the products in the figure gives $D_i=C_i$ for $0\leq i<10$
over any commutative ring. The same zero-output rule applies at $Q_7=0$.

\begin{remark}
\label{rem:hiip-parameter-selection}
Our tests show that the $29M$ schedule reduces latency for
\texttt{p308\_633}, \texttt{p374\_117} and \texttt{p474\_593}; the other
three parameters retain $24M$. For larger limb counts, extra products and
packing costs can offset the benefit of shorter dependencies.
\end{remark}

\subsection{Dynamic Programming}
\label{sec:theta-dp}

We adapt the dynamic programming strategy in~\cite[Section 5.3]{wen2026avx512}
to the $N=e-3$ generic MIKE steps after gluing. Let $G_N^b(m,d)$ denote the minimum cost of a subtree of $m$ steps
with $d$ saved point pairs and doubling coefficients already available in
the SIMD layout. The index $b$ specifies the input coordinate system.
It is $0$ for theta coordinates before the first generic step and $1$
for dual theta coordinates thereafter.

Let $D_\theta(k,d)$ be the cost of $k$ consecutive doublings of each
tracked point. We fit
\[
 D_\theta(k,d)=\alpha_\theta k+\beta_\theta+\delta_\theta(d),
 \qquad k\geq1,
\]
where $\alpha_\theta$ is the cost per doubling of both points,
$\beta_\theta$ covers loading, final normalization and stores once per
sequence, and $\delta_\theta(d)$ is a fitted depth-dependent residual.
The cost $P_\theta(d)$ covers computing and packing doubling coefficients.
The leaf cost $L_\theta^b(d)$ covers codomain construction and evaluation
of $2d$ saved points, including the Hadamard transforms required by the
entry coordinates. Preparation and later-step costs use medians by depth.
For the first step, we use its measured construction cost and calibrate
evaluation by the median ratio of in-chain to isolated measurements.

A cut $1\leq k<m$ saves the active pair and doubles each point $k$ times.
The left subtree stays on the same fourfold, reuses the doubling
coefficients, and evaluates the saved pair. Its images start the right
subtree on a new fourfold in dual theta coordinates. The right subtree
needs new doubling coefficients only if $k>1$. Thus
\begin{equation}
\begin{aligned}
 G_N^b(1,d)&=L_\theta^b(d),\\
 G_N^b(m,d)&=\min_{1\leq k<m}\bigl[
 D_\theta(k,d)+G_N^b(m-k,d+1)\\
 &\quad{}+G_N^1(k,d)+[k>1]P_\theta(d)\bigr].
\end{aligned}
\label{eq:theta-dp-ready}
\end{equation}
Here $[k>1]$ is $1$ if $k>1$ and $0$ otherwise. Feasible states have
$1\leq m\leq N$ and $0\leq d\leq h$, where $h$ is the maximum number of
saved pairs. A non-leaf additionally requires $d<h$. Other states cost
$+\infty$. Gluing supplies the root's coefficients for $G_N^0(N,0)$.
Packing the input points and preparing the coefficients returned by the
chain incur fixed costs outside the recurrence.

\begin{algorithm}[!t]\small
\caption{\textsc{ThetaDP}$(N,h;D_\theta,P_\theta,L_\theta^0,L_\theta^1)$}
\label{alg:mike-theta-dp}
\begin{algorithmic}[1]
\alginputline{Require}{Generic length $N\geq1$, depth bound $h\geq1$,
and cost functions $D_\theta,P_\theta,L_\theta^0,L_\theta^1$}
\alginputline{Ensure}{Costs $G_N^b(m,d)$ with coefficients already prepared, and cuts
$\mathsf{cut}_b[d,m]$, for $b\in\{0,1\}$}
\State Initialize $G_N^b(m,d)\gets+\infty$ and $\mathsf{cut}_b[d,m]\gets0$
\Statex\hspace{\algorithmicindent}for $1\leq m\leq N$, $0\leq d\leq h$ and $b\in\{0,1\}$
\For{$d\gets0$ to $h$}
 \For{$b\in\{0,1\}$}
  \State $G_N^b(1,d)\gets L_\theta^b(d)$
 \EndFor
\EndFor
\For{$d\gets h-1,h-2,\ldots,0$}
 \For{$m\gets2$ to $N$}
  \For{$k\gets1$ to $m-1$}
   \State $r\gets G_N^1(k,d)+[k>1]P_\theta(d)$
   \State $t\gets D_\theta(k,d)+r$
   \For{$b\in\{0,1\}$}
    \State $v\gets t+G_N^b(m-k,d+1)$
    \If{$v<G_N^b(m,d)$}
     \State $G_N^b(m,d)\gets v$; $\mathsf{cut}_b[d,m]\gets k$
    \EndIf
   \EndFor
  \EndFor
 \EndFor
\EndFor
\State \Return $(G_N^0,G_N^1,\mathsf{cut}_0,\mathsf{cut}_1)$
\end{algorithmic}
\end{algorithm}

\begin{algorithm}[!t]\small
\caption{Execution of the four-dimensional theta chain}
\label{alg:mike-theta-chain}
\begin{algorithmic}[1]
\alginputline{Require}{Gluing codomain $\mathcal A_{\rm glue}$, its packed
point pair $T_{\rm glue}$ and doubling coefficients $c$, length $N$,
depth bound $h$ and cuts $\mathsf{cut}_0,\mathsf{cut}_1$}
\alginputline{Ensure}{Final fourfold $\mathcal A$ and $b_{\mathcal A}$}
\State Allocate $h+1$ entries for each of $T$ and $m$
\State $(\mathcal A,j,b)\gets(\mathcal A_{\rm glue},0,0)$
\State $(T[0],m[0])\gets(T_{\rm glue},N)$
\While{$j\geq0$}
 \If{$b=1$ and $m[j]>1$}
  \State $c\gets\Call{Prepare}{b_{\mathcal A}}$
 \EndIf
 \While{$m[j]>1$}
  \State $k\gets\mathsf{cut}_b[j,m[j]]$
  \State $T[j+1]\gets\Call{Double}{T[j],k,c}$
  \State $(m[j+1],j)\gets(m[j]-k,j+1)$
 \EndWhile
 \State $(\mathcal A,b_{\mathcal A})\gets\Call{Codomain}{\mathcal A,T[j],b}$
 \For{$0\leq i<j$}
  \State $T[i]\gets\Call{Evaluate}{T[i],b_{\mathcal A},b}$
  \State $m[i]\gets m[i]-1$
 \EndFor
 \State $(j,b)\gets(j-1,1)$
\EndWhile
\State \Return $(\mathcal A,b_{\mathcal A})$
\end{algorithmic}
\end{algorithm}

\begin{table*}[!t]
\centering
\footnotesize
\setlength{\tabcolsep}{3pt}
\caption{Complete Keygen and Exchange on x86 processors.}
\label{tab:mike-complete-performance}
\begin{tabular}{@{}llrrrrrr@{}}
\toprule
& & \shortstack{Ref. C\\(64-bit asm.)}
& \multicolumn{2}{c}{AVX-512 ref.-style} & \multicolumn{3}{c}{AVX-512 DP}\\
\cmidrule(lr){4-5}\cmidrule(l){6-8}
Parameter & API & Cycles & Cycles & Speedup & Cycles & Speedup & Reduction (\%)\\
\midrule
\multicolumn{8}{@{}l}{\textbf{Intel Core i7-11800H}}\\
\texttt{p308\_633} & Keygen & 2,096,221 & 1,018,358 & $2.058\times$ & 964,424 & $2.174\times$ & $5.30$ \\
 & Exchange & 15,637,792 & 6,725,282 & $2.325\times$ & 6,581,990 & $2.376\times$ & $2.13$ \\
\addlinespace[2pt]
\texttt{p374\_117} & Keygen & 4,728,937 & 2,144,814 & $2.205\times$ & 2,053,002 & $2.303\times$ & $4.28$ \\
 & Exchange & 33,649,715 & 13,045,988 & $2.579\times$ & 12,880,226 & $2.613\times$ & $1.27$ \\
\addlinespace[2pt]
\texttt{p474\_593} & Keygen & 7,048,770 & 2,647,286 & $2.663\times$ & 2,559,366 & $2.754\times$ & $3.32$ \\
 & Exchange & 46,796,852 & 17,307,058 & $2.704\times$ & 17,107,548 & $2.735\times$ & $1.15$ \\
\addlinespace[2pt]
\texttt{p566\_77} & Keygen & 15,353,847 & 6,040,752 & $2.542\times$ & 5,865,572 & $2.618\times$ & $2.90$ \\
 & Exchange & 98,703,110 & 38,048,134 & $2.594\times$ & 37,129,742 & $2.658\times$ & $2.41$ \\
\addlinespace[2pt]
\texttt{p628\_317} & Keygen & 14,562,729 & 5,665,876 & $2.570\times$ & 5,501,632 & $2.647\times$ & $2.90$ \\
 & Exchange & 92,875,967 & 35,009,922 & $2.653\times$ & 34,235,914 & $2.713\times$ & $2.21$ \\
\addlinespace[2pt]
\texttt{p758\_41} & Keygen & 38,999,892 & 13,798,512 & $2.826\times$ & 13,305,582 & $2.931\times$ & $3.57$ \\
 & Exchange & 235,357,899 & 74,346,014 & $3.166\times$ & 73,578,492 & $3.199\times$ & $1.03$ \\
\midrule
\multicolumn{8}{@{}l}{\textbf{AMD Ryzen 7 9700X}}\\
\texttt{p308\_633} & Keygen & 1,573,314 & 772,787 & $2.036\times$ & 734,863 & $2.141\times$ & $4.91$ \\
 & Exchange & 12,373,902 & 4,307,661 & $2.873\times$ & 4,234,701 & $2.922\times$ & $1.69$ \\
\addlinespace[2pt]
\texttt{p374\_117} & Keygen & 3,627,442 & 1,737,417 & $2.088\times$ & 1,625,697 & $2.231\times$ & $6.43$ \\
 & Exchange & 26,432,173 & 8,139,714 & $3.247\times$ & 8,089,402 & $3.268\times$ & $0.62$ \\
\addlinespace[2pt]
\texttt{p474\_593} & Keygen & 5,300,592 & 2,010,238 & $2.637\times$ & 1,929,526 & $2.747\times$ & $4.02$ \\
 & Exchange & 36,591,350 & 10,453,990 & $3.500\times$ & 10,335,202 & $3.540\times$ & $1.14$ \\
\addlinespace[2pt]
\texttt{p566\_77} & Keygen & 11,527,632 & 4,568,189 & $2.523\times$ & 4,435,740 & $2.599\times$ & $2.90$ \\
 & Exchange & 77,669,748 & 23,523,254 & $3.302\times$ & 22,810,260 & $3.405\times$ & $3.03$ \\
\addlinespace[2pt]
\texttt{p628\_317} & Keygen & 10,938,832 & 4,238,083 & $2.581\times$ & 4,109,491 & $2.662\times$ & $3.03$ \\
 & Exchange & 72,245,239 & 21,592,645 & $3.346\times$ & 21,232,595 & $3.403\times$ & $1.67$ \\
\addlinespace[2pt]
\texttt{p758\_41} & Keygen & 28,365,898 & 10,499,932 & $2.702\times$ & 9,977,090 & $2.843\times$ & $4.98$ \\
 & Exchange & 179,935,482 & 45,648,526 & $3.942\times$ & 45,281,617 & $3.974\times$ & $0.80$ \\
\bottomrule\end{tabular}
\end{table*}

Algorithm~\ref{alg:mike-theta-dp} computes the cuts in $O(hN^2)$ time
and $O(hN)$ space. Algorithm~\ref{alg:mike-theta-chain} uses the cuts
to execute the generic chain. The entries $T[j]$ and $m[j]$ hold a packed
point pair and its remaining chain length. The reference strategy takes
$k=\lfloor m[j]/2\rfloor$.

\textsc{Prepare} computes $c=(c_0,c_1)$ by~\eqref{eq:coefficient-preparation},
using the $16M$ inversion and its fallback in
Section~\ref{sec:projective-reciprocals}. Gluing prepares the initial $c$
using the inversion in Fig.~\ref{fig:gluing-inversion-simd}(a).
\textsc{Double} applies~\eqref{eq:theta-doubling-circuit} $k$ times
to each point, reusing $c$ throughout the descent.

\textsc{Codomain} uses the transformed point coordinates
in~\eqref{eq:hiip-known-lifts} and the $24M$ or $29M$ HIIP construction
of Section~\ref{sec:hiip-construction}. \textsc{Evaluate}
applies~\eqref{eq:theta-evaluation-circuit} to each saved point and
returns its image in dual theta coordinates. Both apply $H$ to the input
points first when $b=1$. For doubling and evaluation, the sixteen
coordinates of each point stay packed in two groups of eight.

\section{Performance Evaluation and Comparison}
\label{sec:performance}

We measure complete Keygen and Exchange for all six parameter sets using the
arithmetic of Section~\ref{sec:field-measurements}. We compare with the
reference C implementation, which uses an optimized 64-bit BMI2/ADX
backend~\cite{mike_c2026}.

\noindent\textbf{Benchmark methodology.}
Experiments use an Intel Core i7-11800H (Ubuntu~24.04, Clang~18.1.3)
and an AMD Ryzen~7~9700X (Ubuntu~26.04.1 LTS, Clang~21.1.8).
Both systems run with boost and simultaneous multithreading (SMT) disabled.
Release builds enable AVX-512IFMA/VBMI, BMI2 and ADX.
Both processors use the same stored EC and theta cuts, and each speedup
uses the reference C measured on that processor.
The two AVX-512 builds use the same arithmetic with either fixed cuts
(ref.-style) or dynamic programming (DP) for both chains.
We measure elapsed cycles using serialized reads of the timestamp counter.
We time the complete byte interfaces \texttt{mike\_keypair} and
\texttt{mike\_exchange} for Keygen and Exchange, respectively. We report
median cycle counts for complete operations and mean cycle counts for the
individual stages of the reference implementation. Speedup is the baseline
cycle count divided by the optimized cycle count. The DP cycle reduction
for each complete operation is
$100(1-\text{DP cycles}/\text{ref.-style cycles})\%$.

\noindent\textbf{Correctness testing.}
Differential tests cover field, curve, and theta arithmetic as well as
complete Keygen and Exchange for all six parameter sets. Matching inputs give identical public keys and
shared secrets, and both parties obtain the same shared secret.

\noindent\textbf{Reference cycle profile.}
Across the six parameter sets on the Intel Core i7-11800H, the EC isogeny
chain accounts for $77.6$--$80.4\%$ of reference Keygen cycles, and kernel
computation accounts for $19.6$--$22.3\%$. In reference Exchange, the
generic four-dimensional theta chain accounts for $85.4$--$88.3\%$ of
cycles, and kernel preparation and gluing account for $11.1$--$12.1\%$.
We target the EC and theta chains in Sections~\ref{sec:ec-chains}
and~\ref{sec:theta-chains}, respectively.

\noindent\textbf{Complete Keygen and Exchange.}
Table~\ref{tab:mike-complete-performance} compares complete Keygen and
Exchange cycle counts on both processors for all six parameter sets.
Each comparison uses a reference C baseline measured on the same processor.
Keygen and Exchange achieve
$2.17$--$2.93\times$ and $2.38$--$3.20\times$ speedups on Intel, and
$2.14$--$2.84\times$ and $2.92$--$3.97\times$ on AMD, respectively.
Both operations attain their largest speedup at \texttt{p758\_41} on each processor.

Exchange achieves a larger speedup on the Ryzen~7~9700X for all six
parameter sets. Its Zen~5 core has two full-width 512-bit floating-point
FMA pipelines~\cite[slide~9]{cohen2024zen5hotchips}. The Core i7-11800H
combines two 256-bit execution paths for 512-bit floating-point
FMA~\cite[Sec.~12.9]{fog2026microarchitecture}. For the integer
arithmetic used by MIKE, Table~\ref{tab:intel-amd-ifma} shows that Zen~5 can
issue two independent 512-bit IFMA instructions per cycle, compared with
one on Tiger Lake, and can execute immediate shifts on separate pipes.
These execution resources can help overlap product accumulation and carry
extraction in the four-dimensional theta chain. Keygen speedups are
similar across the two processors.

\section{Conclusion}
\label{sec:conclusion}

We presented AVXMIKE, a low-latency AVX-512 constant-time implementation of MIKE. It covers all six FastMIKE and RigorousMIKE
parameter sets on x86 processors. To reduce the cost of a single protocol
call, we use a Montgomery bias to eliminate a conditional
subtraction in extension-field multiplication, simplify projective
inversion in theta coordinates, and reorder multiplications to shorten
dependency chains and expose more SIMD parallelism. We also use dynamic
programming with measured SIMD costs to select strategies for the
elliptic-curve and four-dimensional theta isogeny chains. Across the
two x86 processors evaluated, AVXMIKE accelerates complete Keygen and
Exchange by up to $2.93\times$ and $3.97\times$, respectively, over the
reference implementation with optimized 64-bit field assembly. These
results provide a basis for evaluating MIKE in practical applications. We believe that 
the proposed approaches to modular reduction, multiplication scheduling,
and chain strategy selection for isogeny evaluation would also help accelerate other
isogeny-based post-quantum schemes.

\FloatBarrier

\section*{Acknowledgments}

This work was supported by the National Natural Science Foundation of China under Grant No. 12441107 and No. 61972420.  The authors used OpenAI Codex (GPT-6.1 Sol) to review the wording and grammar of the initial manuscript and to assist with code review, bug fixes, and testing of the accompanying AVXMIKE implementation. The authors manually reviewed all AI-assisted changes and take responsibility for the final manuscript and source code.

\IEEEtriggeratref{99}
\bibliographystyle{IEEEtran}
\bibliography{references}

\end{document}